\documentclass[aps,prd,superscriptaddress,twocolumn]{revtex4-2}

\usepackage{placeins}
\usepackage{graphicx}
\usepackage{dcolumn}
\usepackage{bm}
\usepackage{xspace}
\usepackage{hyperref}
\usepackage{subfigure}

\usepackage[mathlines]{lineno}

\newcommand{\pt}{\ensuremath{p_{\mathrm{T}}}}
\newcommand{\Nch}{\ensuremath{N_{\mathrm{ch}}}}

\newcommand{\herwig}{\textsc{Herwig}}
\newcommand{\pythia}{\textsc{Pythia}}
\newcommand{\epos}{\textsc{Epos}}

\newcommand{\pythiaeight}{\mbox{\pythia\,8}}
\newcommand{\pythiaeightthree}{\mbox{\pythia\,8.3}}
\newcommand{\herwigseven}{\mbox{\herwig\,7}}
\newcommand{\herwigseventwo}{\mbox{\herwig\,7.2}}
\newcommand{\eposfour}{\mbox{\epos\,4}}

\let\etaa=\eta
\def\eta{\ensuremath{\etaa}}%

\newcommand{\etamod}{\ensuremath{|\eta|}}

\newcommand{\ptmean}{\ensuremath{\langle \pt \rangle}}

\usepackage{orcidlink}
\newcommand{\orcidGP}{\orcidlink{0000-0003-2513-2459}} 
\newcommand{\orcidLS}{\orcidlink{0000-0003-4749-5250}} 

\begin{document}

\title{Exploring the structure of isotropic events in $pp$ collisions\\ using the flattenicity event shape variable}

\author{Leonid Serkin\orcidLS}
\email{Contact author: lserkin@ciencias.unam.mx}
\affiliation{Facultad de Ciencias, Universidad Nacional Aut\'onoma de M\'exico, Circuito Exterior s/n, Ciudad de M\'exico 04510, M\'exico}

\author{Guy Pai\'c\orcidGP}
\affiliation{Instituto de Ciencias Nucleares, Universidad Nacional Aut\'onoma de M\'exico, Apartado Postal 70-543, Ciudad de M\'exico 04510, M\'exico}

\author{Ana Paula Sánchez Rodríguez}
\affiliation{Facultad de Ciencias, Universidad Nacional Aut\'onoma de M\'exico, Circuito Exterior s/n, Ciudad de M\'exico 04510, M\'exico}

\date{\today}%
     
\begin{abstract}
In this paper we apply the recently introduced flattenicity event shape variable to study inelastic proton-proton collisions at $\sqrt{s} = 13$~TeV.
We use this observable to identify events characterized by an extended structure of low momentum tracks filling in a quasi-isotropic way the pseudorapidity-azimuth phase space, the so-called hedgehog-like events. We study flattenicity using several state-of-the-art Monte Carlo event generators, such as Pythia~8, Herwig~7 and EPOS~4. We compare the flattenicity event shape with other event shape variables commonly used to study the structure of events, such as aplanarity, centrality, sphericity, transverse thrust and transverse spherocity. We find that flattenicity is strongly correlated with charged-particle multiplicity, and its accessible range at low multiplicity is bounded by the finite cell occupancy. At fixed multiplicity, it retains a moderate correlation with transverse spherocity
and thrust, and selects events with a softer and narrower transverse-momentum distribution. Our results indicate that it provides complementary information in studying the global shape of an event and could improve our understanding of the underlying physics of the particular hedgehog-like phase-space probed by this newly introduced variable. 
\end{abstract}

\maketitle

\section{Introduction}
One of the most direct approaches to probe the underlying dynamics of particle collisions and test the theoretical predictions of quantum chromodynamics (QCD) is through the analysis of event shape variables~\cite{Banfi:2004nk, Banfi:2010xy,Franceschini:2022vck}. These variables are instrumental in classifying the nature of different processes and shed light on the geometrical and topological configurations of the final-state particles produced in high-energy collisions at PETRA~\cite{PLUTO:1981inb, TASSO:1990cdg}, ISR~\cite{AxialFieldSpectrometer:1983drg}, S$p\bar{p}$S~\cite{UA1:1987esv, UA2:1987hpe}, SLC~\cite{SLD:1994idb},
LEP~\cite{ALEPH:2003obs, OPAL:2004wof, DELPHI:2003yqh, L3:2004cdh}, HERA~\cite{ZEUS:2002tyf, H1:2005zsk}, Tevatron~\cite{D0:2008wma, CDF:2011yfm} and the LHC~\cite{ALICE:2012cor, ATLAS:2012tch, CMS:2014tkl, CMS:2018svp, ATLAS:2020vup}.

Event shape variables serve not only to distinguish between jet-dominated events and more isotropic distributions of final-state particles but also to explore the evolution of these events with respect to collision energy and particle multiplicity. This exploration offers valuable insights into the interplay between hard and soft processes in hadronic events, an area of particular interest in the study of QCD~\cite{CMS:2013lua, ALICE:2019bdw, Biro:2024syz}. 

Recent advancements have been made in studying small collision systems, such as proton-proton ($pp$) and proton-lead collisions. In these systems, event shape variables have motivated a number of interpretations that challenge the existing paradigms of QCD and suggest a more complex underlying event structure than previously thought~\cite{OrtizVelasquez:2013ofg, Loizides:2016tew, Bierlich:2017vhg, Zhao:2017rgg, Gu:2022xjn, ATLAS:2023mny}.

In this context, the recent introduction of a new event shape variable, such as flattenicity~\cite{Ortiz:2022zqr, Ortiz:2022mfv,ALICE:2024vaf}, is crucial. This new variable allows for a more nuanced understanding of event structures~\cite{Horvath:2023lho, Altmann:2024icx, Tripathy:2024xzy, Bencedi:2023iib}, particularly in identifying events with an extended structure of low transverse momentum (\pt) tracks that fill the pseudorapidity-azimuth ($\eta-\phi$) phase space in a quasi-isotropic manner, commonly referred to as ``hedgehog'' events~\cite{UA1:1987esv, Quigg:2010ew}. Such events differ from the collimated topologies expected from hard parton scatterings in the perturbative QCD regime. The isotropic nature of hedgehog-like events points towards a different aspect of the collision dynamics, linked to non-perturbative QCD processes that govern the behavior of particles at low momentum transfers.

The analysis of isotropic hedgehog-like events at the LHC is important for several reasons. First, they provide a unique window to investigate particle production in regions of phase space where the final state is characterized by a large number of low-momentum particles distributed in a quasi-uniform way. Second, hedgehog-like events may signal the presence of new physical phenomena or event classes with a richer geometrical structure than usually captured by standard global observables~\cite{Amoroso:2020zrz}. This study aims to delve into the intricacies of flattenicity, comparing it with other established event shape variables to elucidate its contribution to the characterization of isotropic event structures in high-energy collisions.

This paper is organized as follows: Section~II defines the flattenicity along with five additional event shape variables. Section~III introduces the concept of benchmark hedgehog-like event structures. Section~IV discusses the validation of the Monte Carlo models used in this analysis. The main results are shown in Section~V, followed by a correlation study between different event shape variables in Section~VI. Section~VII highlights the complementary information provided by flattenicity with respect to the other event-shape variables. Finally, the conclusions are summarized in Section~VIII.

\section{Definition of flattenicity and other event shape variables}
Flattenicity was originally introduced in~\cite{Ortiz:2022zqr} as the relative standard deviation of the average transverse momentum measured in cells of the
$\eta$--$\phi$ phase space. In the present work, we employ a normalized $p_{\rm T}$-weighted implementation of this observable. This differs from the multiplicity-based implementation subsequently introduced in Refs.~\cite{Ortiz:2022mfv,ALICE:2024vaf}, where the charged-particle multiplicity in each cell is used instead of its transverse-momentum activity. The $\eta-\phi$ phase space is divided into 120 elementary cells ($\rm N_{cell}$), considering 10 bins in $\eta$ and 12 bins in $\phi$. In each cell $i$, the average transverse momentum $(p_{\rm T}^{{\rm cell},i})$ is calculated, and on an event-by-event basis, flattenicity is defined as:
\begin{equation} \label{eq:flattenicity}
\rho = 1 - \frac{\sqrt{\displaystyle\sum_{i=1}^{i=120}{  \left( p_{\rm T}^{{\rm cell},i} - \langle p_{\rm T}^{\rm cells} \rangle \right)^{2}}/{\rm N_{cell}^2  }}}{\langle p_{\rm T}^{\rm cells} \rangle},
\end{equation} 
\noindent
where $\langle p_{\rm T}^{\rm cells} \rangle$ is the average transverse momentum over the total number of 120 cells per event. By construction, $\rho$ is a multiplicity-dependent quantity and ranges from 0 to 1, where low-multiplicity events are expected to have low values of $\rho$, while isotropically distributed events have values of $\rho$ close to 1.

The event centrality~\cite{CDF:2012cpr}, a measure of how much of the event is contained within the central part of the detector, is defined as:
\begin{equation} \label{eq:centrality}
	C =  \frac{ \displaystyle\sum_{i}  {p}_{T,i}   } { \displaystyle\sum_{i} E_{i} },
\end{equation}
where the sum is performed over the transverse momenta ${p}_{T,i}$ and energies $E_i$ of all charged particles in the event. The energies $E_i$ are taken directly from the generator-level four-momenta, without assuming a
common particle mass. Centrality ranges between 0 and 1, where a pencil-like event corresponds to $C=0$ with most of the event’s energy directed along the beam axis, while $C=1$ corresponds to all particles being produced at midrapidity.

One of the most widely used event shape variables is the thrust~\cite{PhysRevLett:39.1587, DeRujula:1978vmq}. The transverse thrust ($T$) for a given event is defined as:
\begin{equation} \label{eq:thrust}
 T = 1 -  \max_{\hat{n}} \frac{\displaystyle\sum_{i} \left| \vec{p}_{\text{T},i} \cdot \hat{n} \right|}{\displaystyle\sum_{i} \left| \vec{p}_{\text{T},i} \right|},
\end{equation}
\noindent
where the sum is performed over the transverse momenta $\vec{p}_{\text{T},i}$ of all charged particles in the event. The thrust axis $\hat{n}_{\text{T}}$ is the unit vector $\hat{n}$ that maximizes the ratio in Eq.~(\ref{eq:thrust}). The transverse thrust ranges from $T = 0$ for a perfectly balanced, pencil-like topology to $T = 1 - \langle |\cos\psi| \rangle = 1 - \frac{2}{\pi}$ for a circularly symmetric distribution of particles in the transverse plane, where $\psi$ is the azimuthal angle between the thrust axis and each respective particle.

In close analogy with the definition of transverse thrust, transverse spherocity ($S_{0}$) is defined~\cite{Banfi:2010xy,Ortiz:2015ttf} for a unit vector $\hat{n_s}$ that minimizes the following ratio:
\begin{equation}\label{eq:sphero}
S_{0} = \frac{ \pi^{2}}{4}  \min_{\hat{n}_s} \left( \frac{ \displaystyle\sum_{i} |\vec p_{ T,i}\times\hat{n}_s|}{  \displaystyle\sum_{i} p_{\rm T_{i}}}  \right) ^{2}.
\end{equation}
By construction, $S_{0}$ is infrared and collinear safe, and ranges from $S_{0} = 0$ for events with back-to-back multijet final states to $S_{0} = 1$ corresponding to isotropic event topologies dominated by multiple soft scatterings.

The aplanarity ($A$) and sphericity ($S$) event variables provide additional information regarding the isotropy of the final-state energy distribution. These two observables are defined in terms of the eigenvalues of the quadratic sphericity tensor of the event~\cite{Parisi:1978eg, PhysRevD.20.2759}, expressed as:
\begin{equation}
S^{\alpha \beta} = \frac{\displaystyle\sum_{i} p^{\alpha}_{i} p^{\beta}_{i}}{\displaystyle\sum_{i} |\vec{p}_{i}|^{2}}~,
\end{equation}
\noindent
where the Greek indices denote the $x$, $y$, and $z$ components of the momentum of the charged particle $i$. The eigenvalues, ordered as $\lambda_1 \geq \lambda_2 \geq \lambda_3$, sum to unity by construction. Aplanarity is defined in terms of the smallest eigenvalue, $\lambda_3$, while sphericity is defined in terms of the two smallest eigenvalues of $S^{\alpha \beta}$:
\begin{equation}
A = \frac{3}{2}\lambda_3; \quad S = \frac{3}{2}(\lambda_2 + \lambda_3).
\end{equation}
\noindent
Aplanarity serves as a measure of how planar an event is. It ranges between 0 and 1/2, where $A = 0$ corresponds to planar events, including back-to-back dijets, and $A = 1/2$ corresponds to isotropic events. Sphericity quantifies the isotropy of an event, representing the degree to which energy and momentum are evenly distributed in all directions. Its scale spans from 0, denoting a balanced dijet event, to 1 for an isotropic event.

\begin{figure*}[t]
\centering
\subfigure[]{
\includegraphics[height=0.11\textwidth, angle=0]{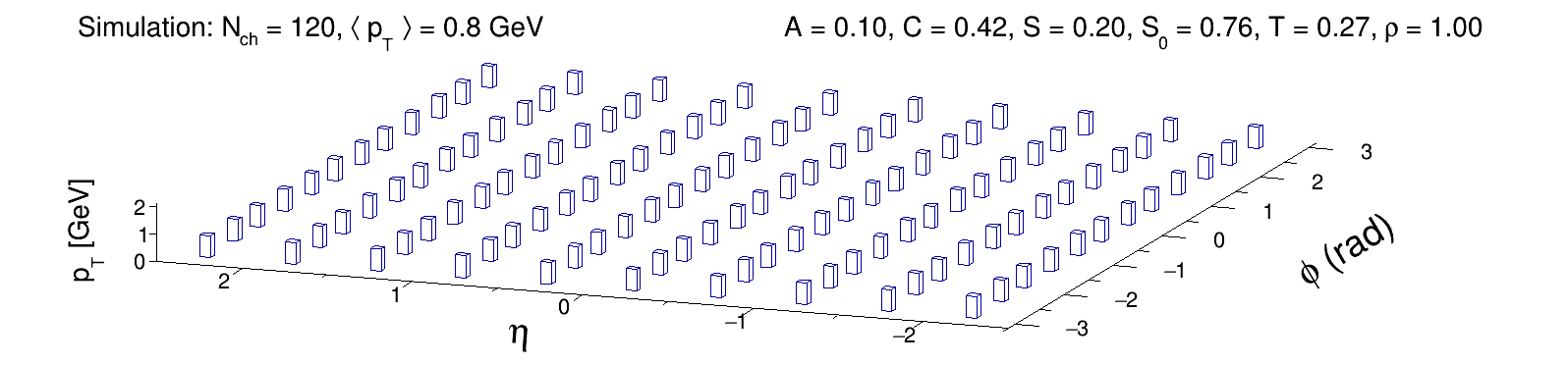}
  \label{fig:FIG1_subfig1}}
\subfigure[]{
\includegraphics[height=0.11\textwidth, angle=0]{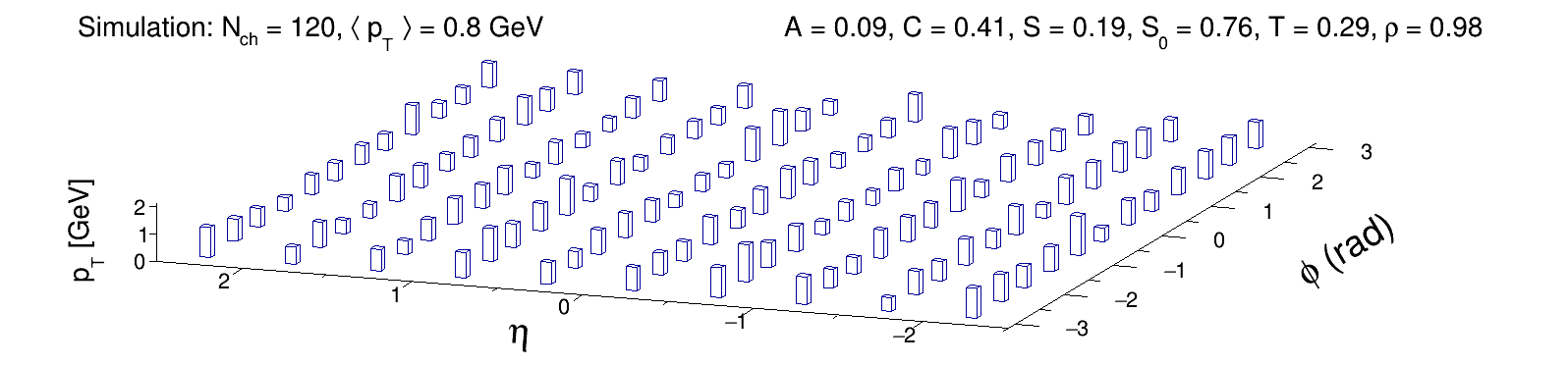}
  \label{fig:FIG1_subfig2}}
\caption{
Benchmark hedgehog-like event configurations displayed as $\eta-\phi-p_{T}$ ``lego'' plots. 
(a) 120 particles with a fixed $p_{T}$ value of 0.8~GeV uniformly distributed in the $\eta-\phi$ phase space, with aplanarity $A=0.10$, centrality $C=0.42$,
sphericity $S=0.20$, transverse thrust $T=0.27$, transverse spherocity $S_0=0.76$, and flattenicity $\rho=1.00$. (b) 120 particles uniformly distributed in the $\eta-\phi$ phase space with randomly distributed~$p_{T}$, with $A=0.09$, $C=0.41$, $S=0.19$, $T=0.29$, $S_0=0.76$ and $\rho=0.98$.}
\label{fig:FIG1} 
\end{figure*}

\section{Benchmark hedgehog-like event structures}
To characterize isotropic events using flattenicity, we construct a series of benchmark hedgehog-like event configurations. Figure~\ref{fig:FIG1_subfig1} represents an ideal hedgehog-like event configuration, with 120 particles uniformly distributed both in $\eta-\phi$ and $p_{T}$ space. This configuration presents only moderate values of aplanarity ($A=0.10$), centrality ($C=0.42$) and sphericity ($S=0.20$), indicating a somewhat spherical event with no significant alignment along any axis. The values of transverse thrust ($T=0.27$) and transverse spherocity ($S_0 = 0.76$) are not maximal, suggesting there is deviation from perfect isotropy. However, in this benchmark event, $ p_{\rm T}^{{\rm cell},i} = 0.8$~GeV for each of the 120 cells and $ \langle p_{\rm T}^{\rm cells} \rangle = 0.8$~GeV since the transverse momentum is uniformly distributed. Therefore, the variance term inside the summation of Eq.~\ref{eq:flattenicity} is zero, and $\rho$ becomes unity, indicating that this is a perfect hedgehog-like event.

Figure~\ref{fig:FIG1_subfig2} showcases a hedgehog-like event with a random $p_{T}$ distribution, maintaining uniform spatial distribution. The values of $A$, $C$, $S$ and $S_0$ are similar to the previous case, indicating comparable overall event shapes. An increase in the value of $T$ indicates minor deviations in particle alignment due to a variation in the transverse momenta. Given that the standard deviation of the $p_{T}$ distribution in this structure is approximately 0.2~GeV, the flattenicity value slightly decreases to $\rho = 0.98$, still indicating that the event structure is almost a perfect hedgehog-like event. 

These benchmark configurations illustrate that flattenicity
approaches unity when the $\eta$--$\phi$ phase space is uniformly populated and the cell-to-cell transverse-momentum fluctuations entering the numerator of Eq.~\ref{eq:flattenicity} are small.

\section{Validation of Monte Carlo samples performance in data}

\begin{figure*}[ht]
  \centering
  \subfigure[]{
  \includegraphics[width=0.37\linewidth]{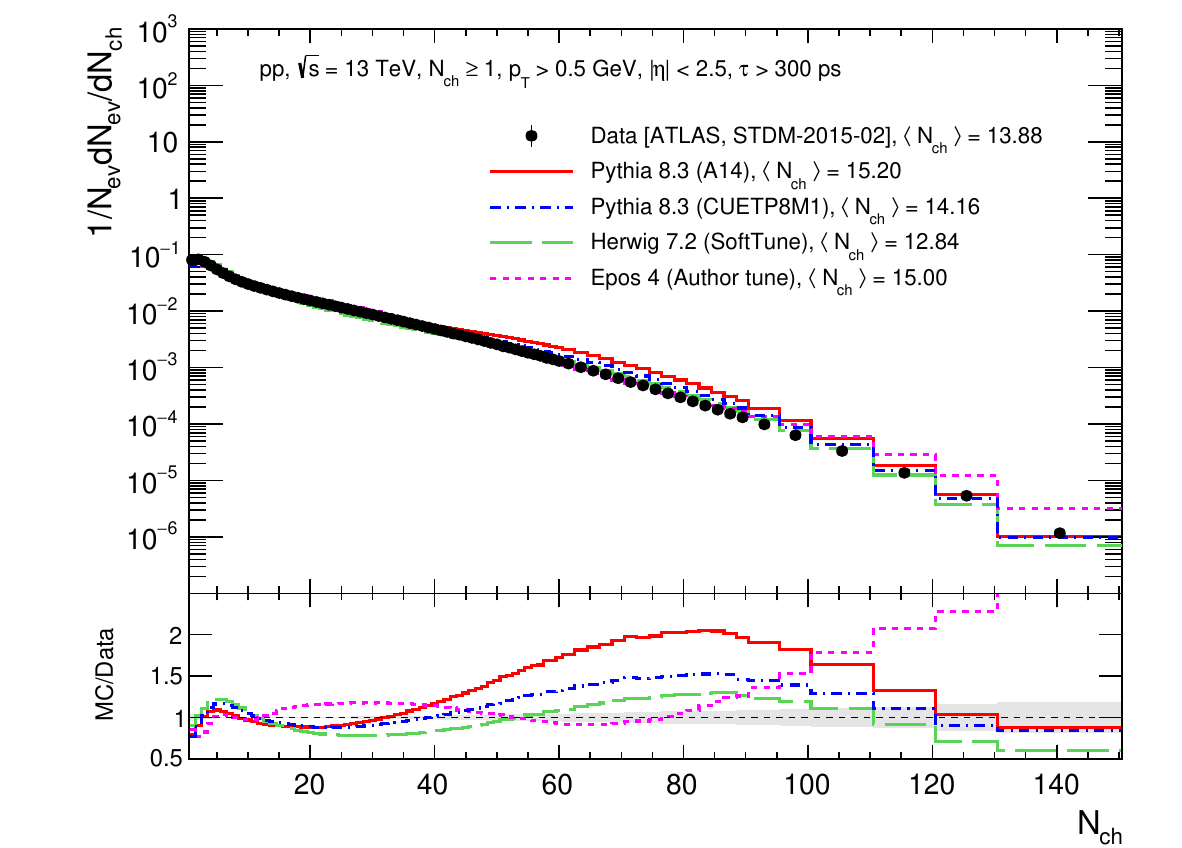}
  \label{fig:FIG2_subfig1}}
  \subfigure[]{
  \includegraphics[width=0.37\linewidth]{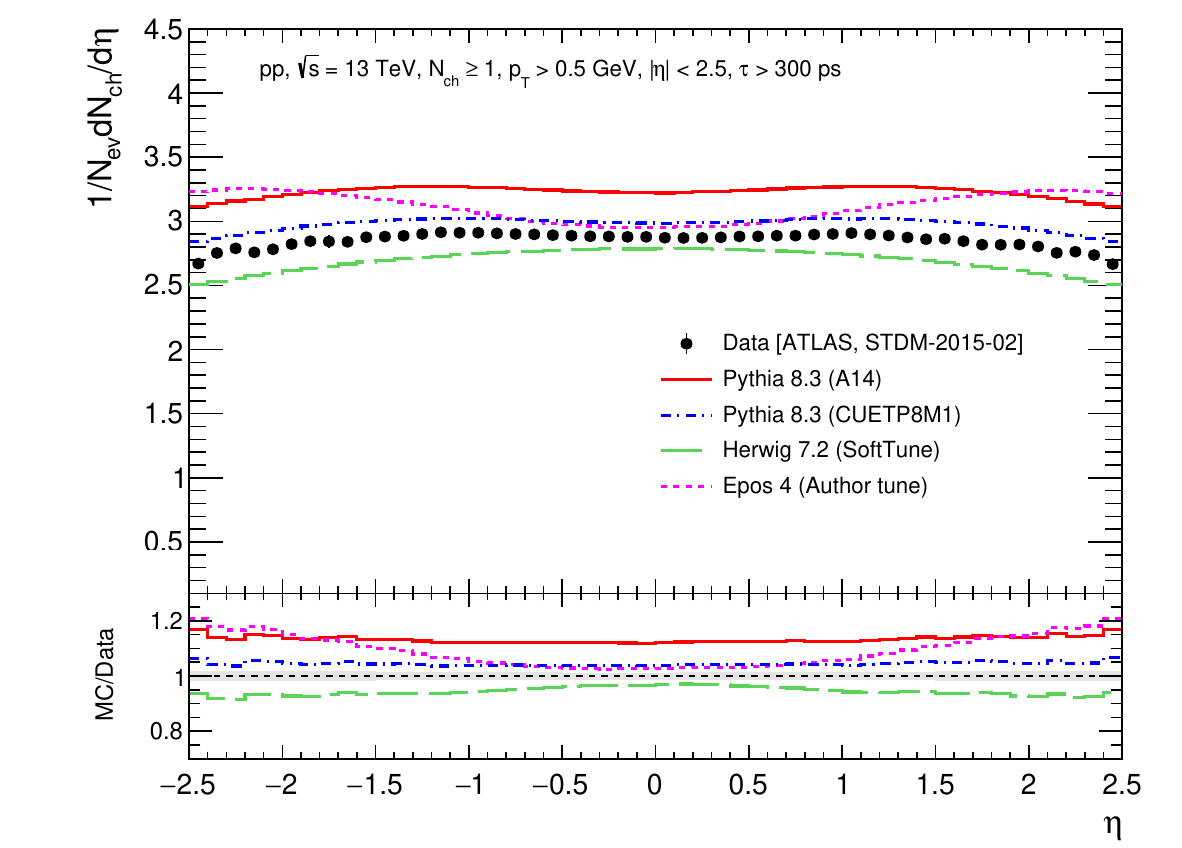}
  \label{fig:FIG2_subfig2}} \quad \quad
  \subfigure[]{
  \includegraphics[width=0.37\linewidth]{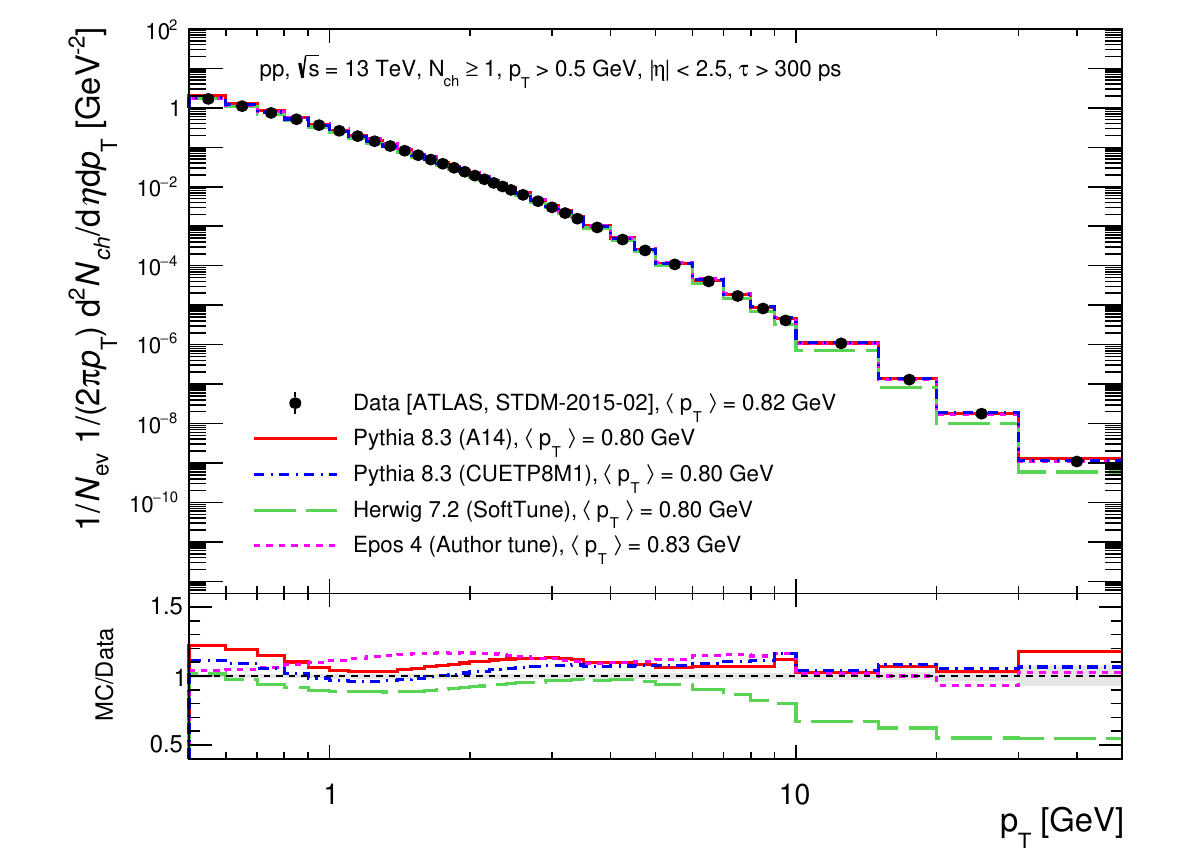}
  \label{fig:FIG2_subfig3}}
  \subfigure[]{
  \includegraphics[width=0.37\linewidth]{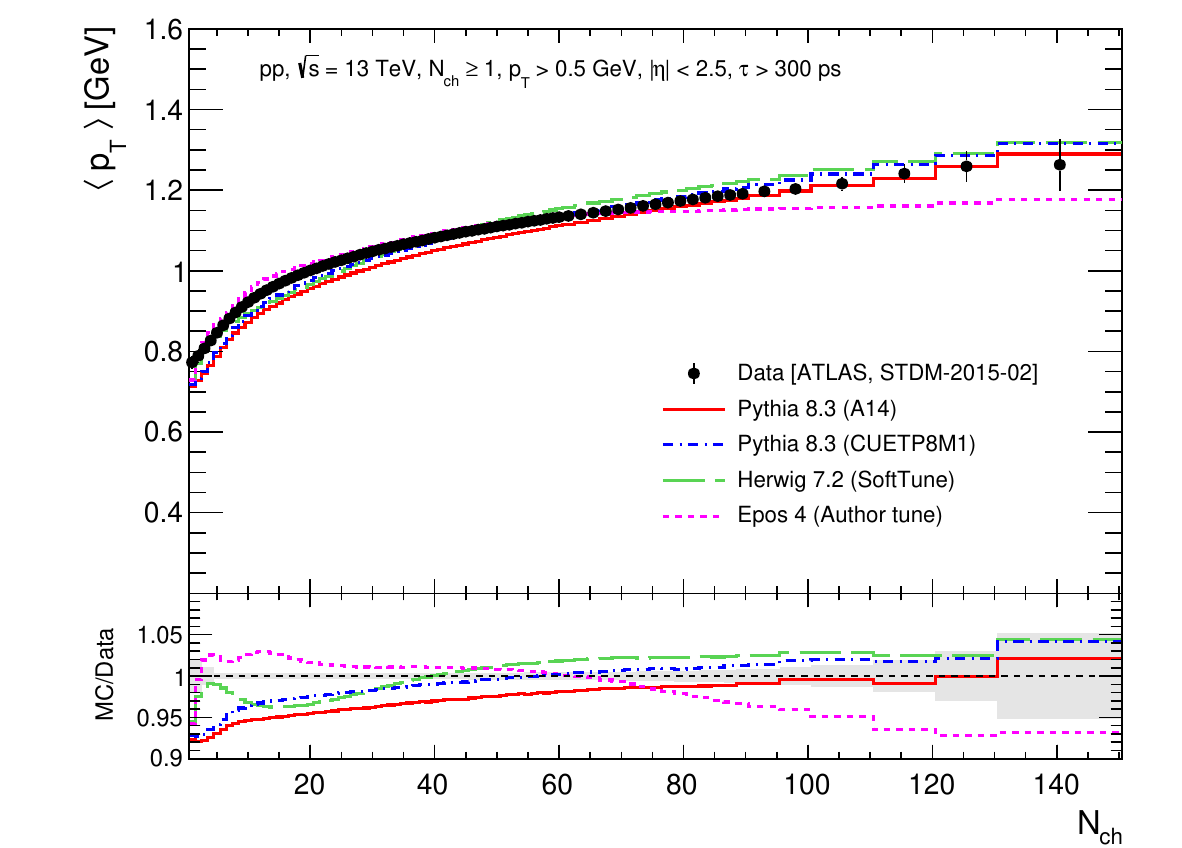}
  \label{fig:FIG2_subfig4}}
  \caption{Primary-charged-particle multiplicities as a function of (a) the multiplicity, $\Nch$, (b) pseudorapidity, $\eta$, (c) transverse momentum, $\pt$ distribution and (d) the mean transverse momentum, $\ptmean$ , versus $\Nch$ in events with $\Nch$ $\geq 1$, $\pt > 500$~MeV and $\etamod < 2.5$. The dots represent the ATLAS data and the curves the predictions from \pythiaeightthree{} with the A14 tune, \pythiaeightthree{} with the CUETP8M1 tune, \herwigseventwo{} with the SoftTune and \eposfour{} with the author tune. The bottom panel in each figure shows the ratio of the MC simulation to data. The colored band in the ratio plot represents the total experimental uncertainty in the data. The vertical bars on the points for the different predictions represent the statistical uncertainties.}
\label{fig:FIG2} 
\end{figure*}

To study event shape distributions, including flattenicity, we use predictions from \pythiaeight, \herwigseven{} and \eposfour{} Monte Carlo (MC) event generators. To accomplish this, we first revise the performance of these MC models in reproducing the 13 TeV $pp$ collision data. We start by considering several distributions of primary charged particles~\footnote{Following ATLAS definition, primary charged particles are defined as those with a mean proper lifetime $\tau > 300$~ps, produced either directly in the $pp$ interaction or from the subsequent decay of particles with a shorter lifetime.} in events with charged-particle multiplicities \Nch{}$\geq 1$ in the range of $\etamod < 2.5$ and with $p_{T} > 0.5$~GeV as measured by the ATLAS Collaboration in $pp$ collisions at $\sqrt{s}=13$~TeV~\cite{ATLAS:2016zkp}.

\begin{figure*}[ht]
\centering
  \subfigure[]{
  \includegraphics[height=0.225\textwidth]{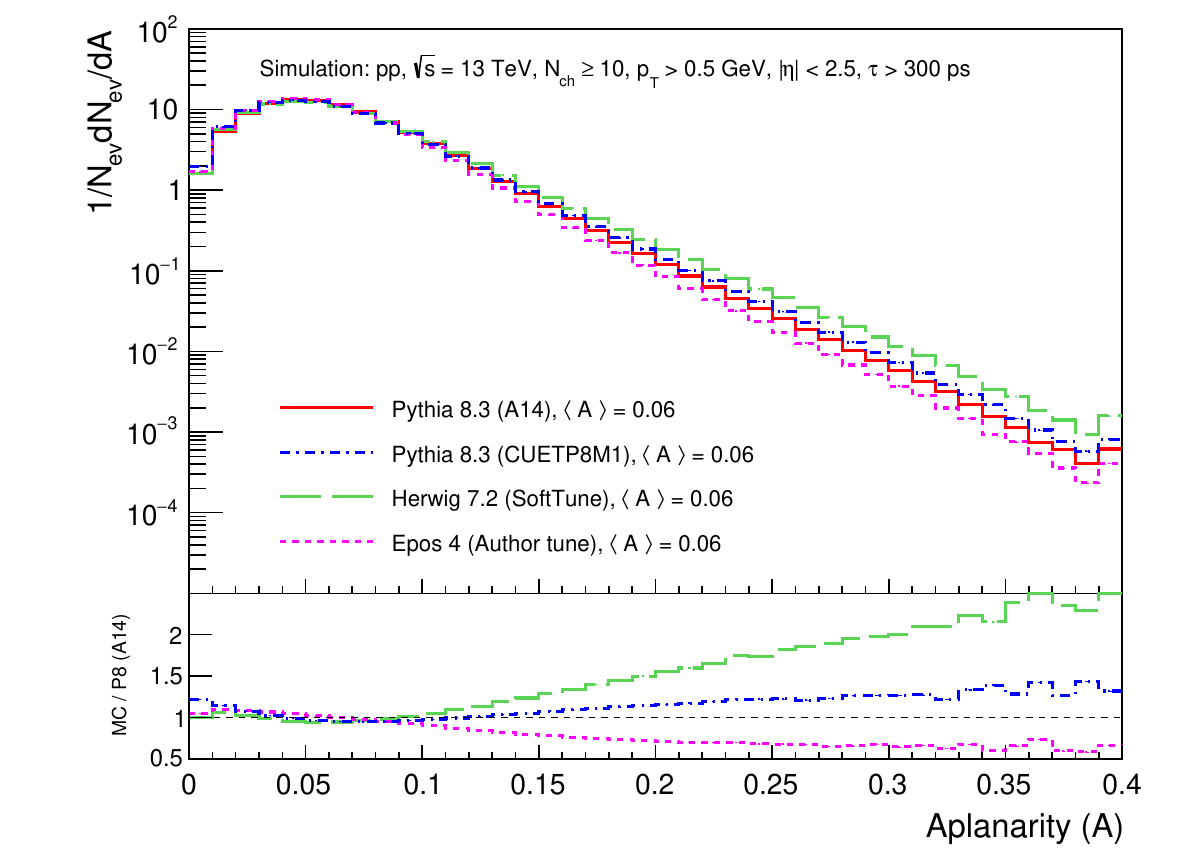}
  \label{fig:FIG3_subfig1}}
  \subfigure[]{
  \includegraphics[height=0.225\textwidth]{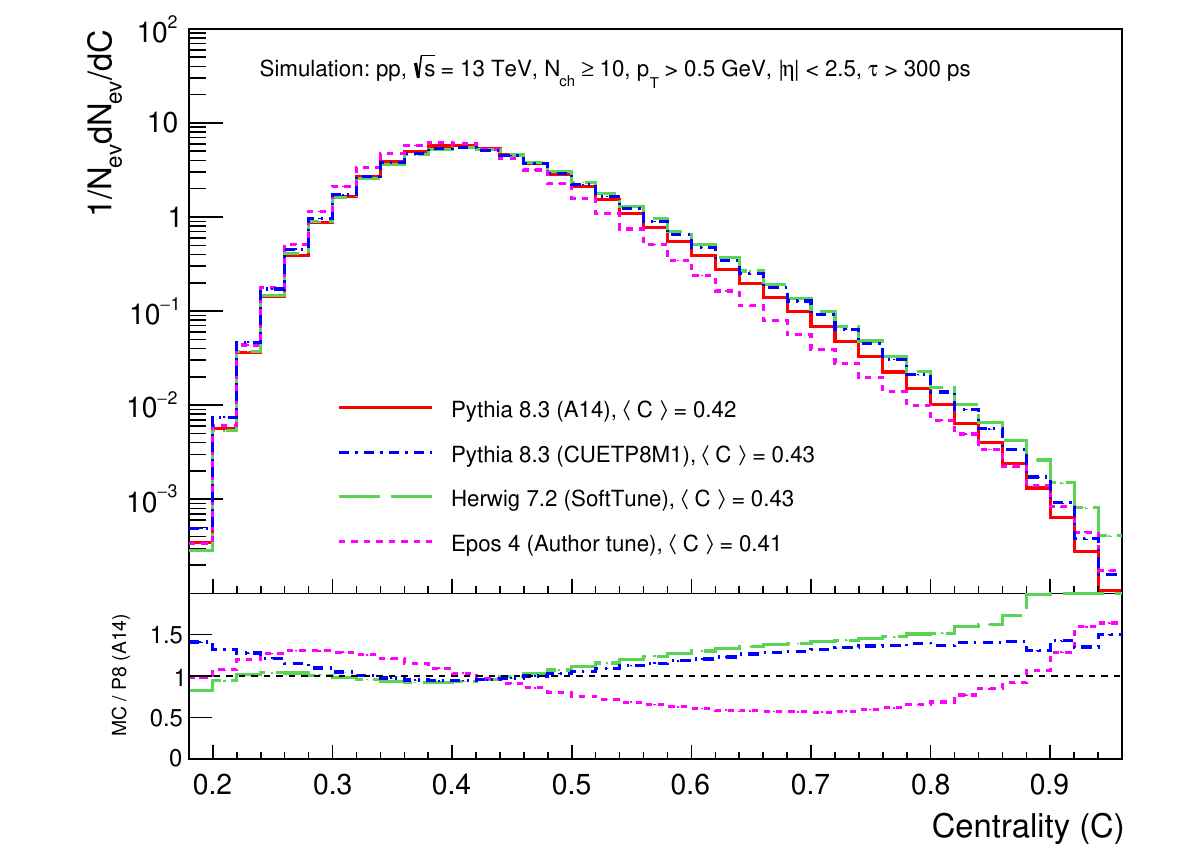}
  \label{fig:FIG3_subfig2}}
  \subfigure[]{
  \includegraphics[height=0.225\textwidth]{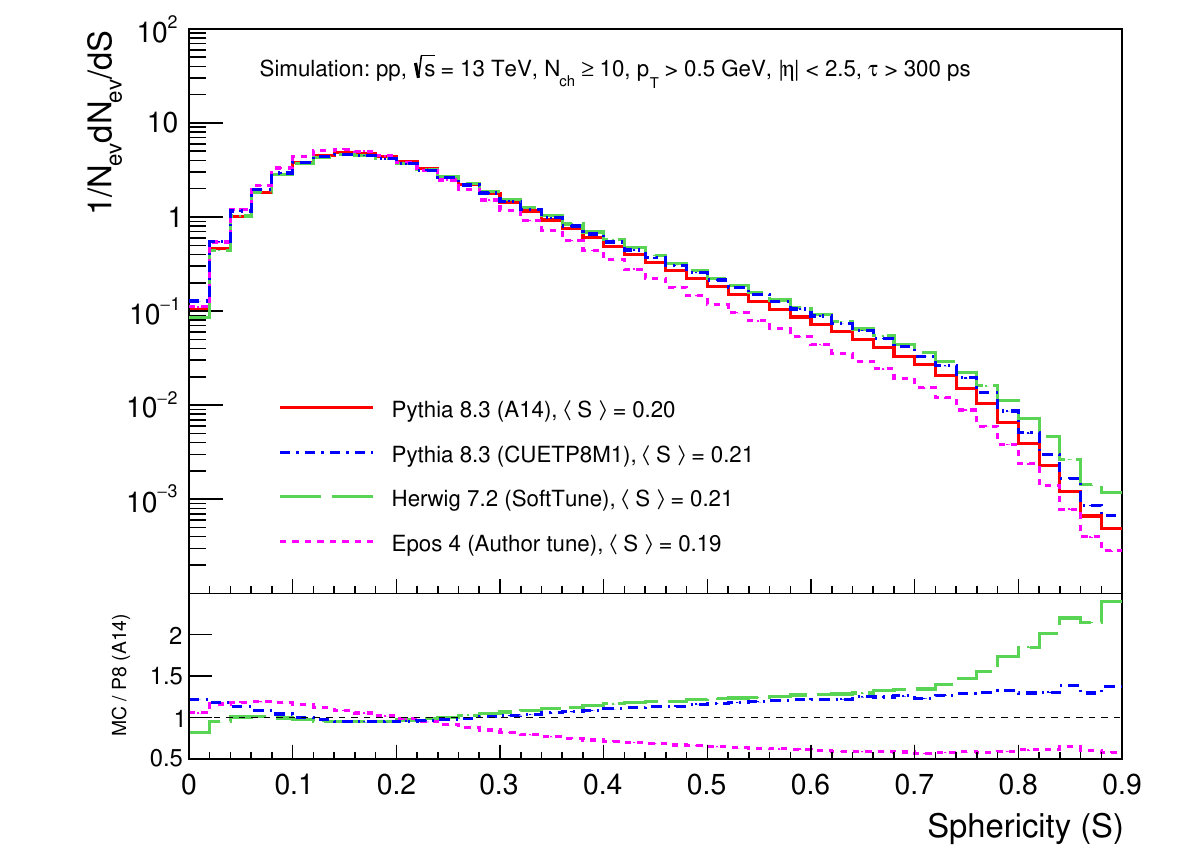} 
  \label{fig:FIG3_subfig3}}
  \subfigure[]{
  \includegraphics[height=0.225\textwidth]{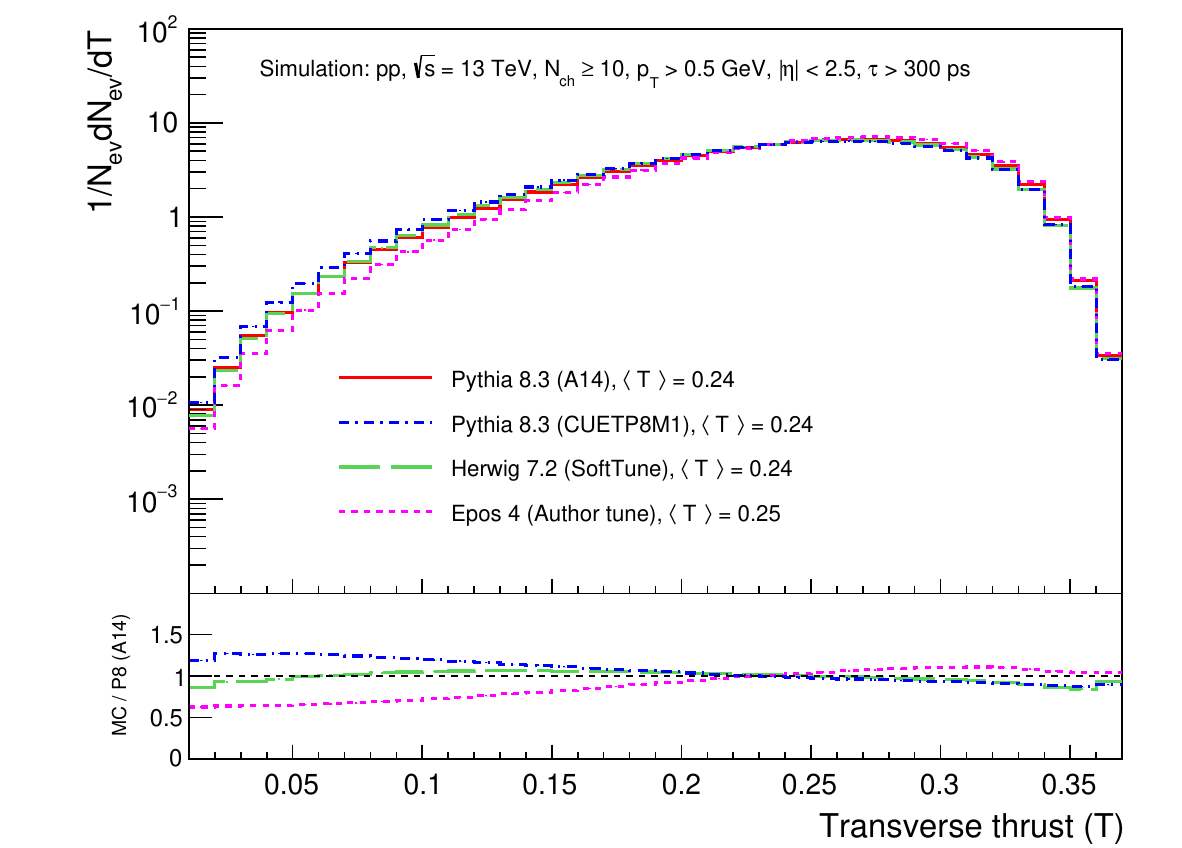}
  \label{fig:FIG3_subfig4}}
  \subfigure[]{
  \includegraphics[height=0.225\textwidth]{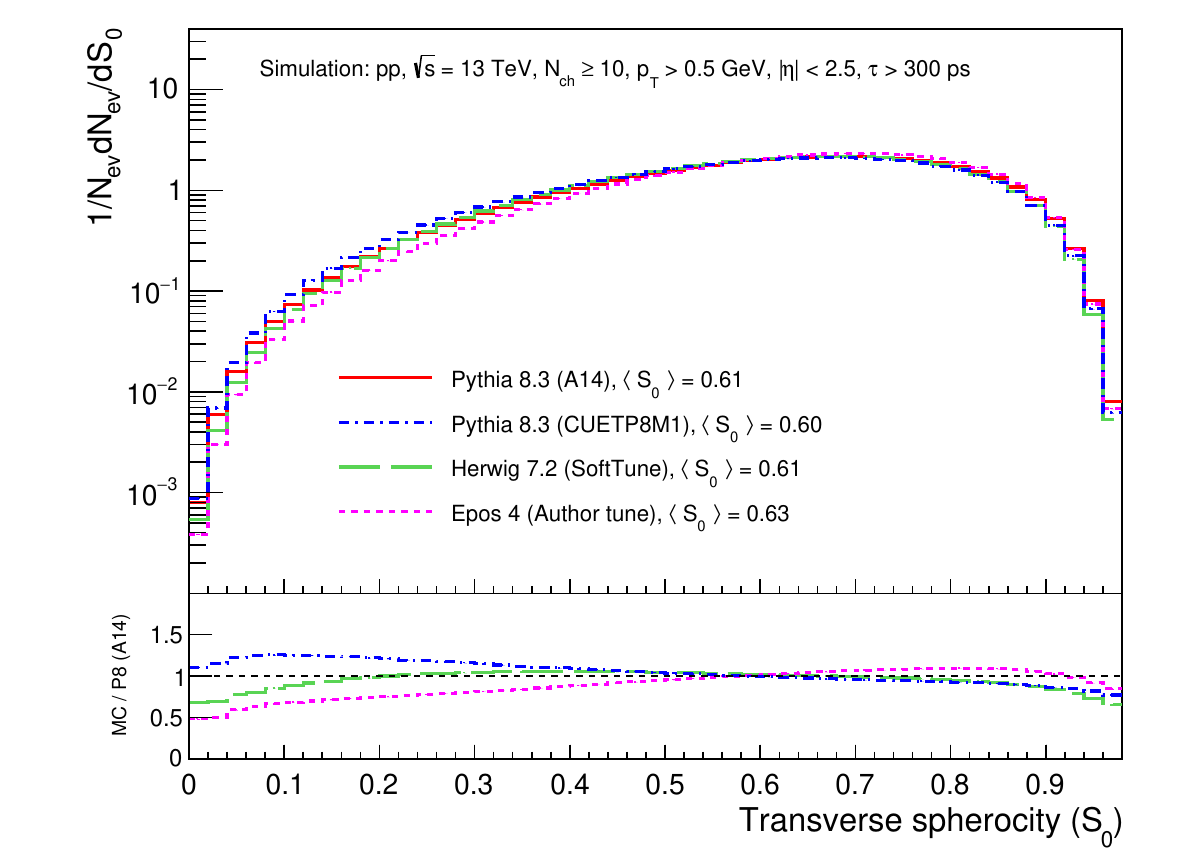}
  \label{fig:FIG3_subfig5}}
  \subfigure[]{
  \includegraphics[height=0.225\textwidth]{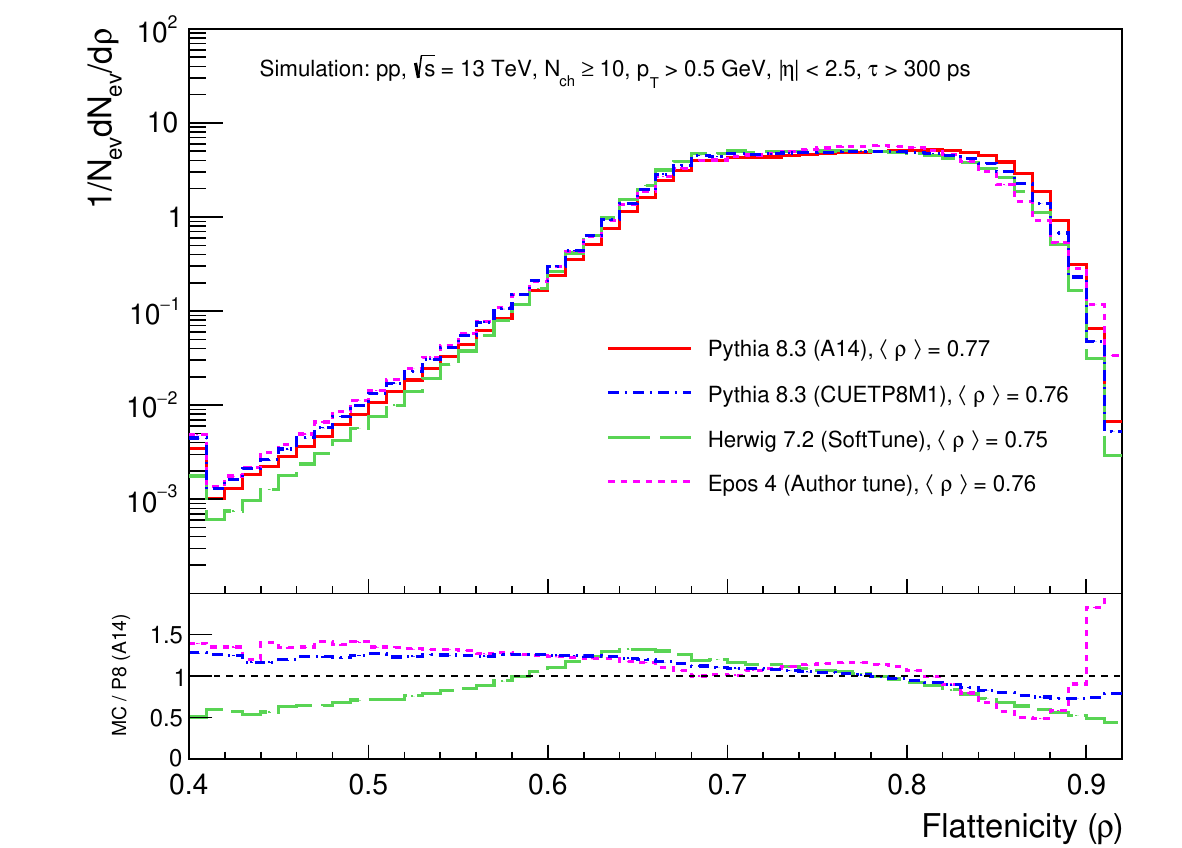}
  \label{fig:FIG3_subfig6}}
\caption{
Normalized distributions of (a) aplanarity, (b) centrality, (c) sphericity, (d) transverse thrust, (e) transverse spherocity and (f) flattenicity as predicted by \pythiaeightthree{} with the A14 tune (solid line), \pythiaeightthree{} with the CUETP8M1 tune (dash-dotted line), \herwigseventwo{} with the SoftTune (dashed line) and \eposfour{} with the author tune (dotted line) in $pp$ collisions at $\sqrt{s}=13$~TeV. Ten or more primary charged particles within $\etamod < 2.5$ and with $p_{T} > 0.5$~GeV were required. The mean values are indicated in each figure. The lower panel of each figure shows the ratio to the nominal \pythiaeightthree{} MC simulation generated with the ATLAS A14 tune.
}
\label{fig:FIG3} 
\end{figure*}

Two sets of inelastic events, including non-diffractive and diffractive components, were simulated using \pythia~8.3~\cite{Sjostrand:2014zea} at $\sqrt{s} = 13$~TeV. The first set, referred to as the nominal \pythiaeightthree{} MC simulation, was generated with the ATLAS A14 tune~\cite{ATL-PHYS-PUB-2014-021}, while the second set used the CMS CUETP8M1 tune~\cite{CMS:2015wcf}. Both simulations employed the NNPDF2.3LO parton distribution function (PDF) set~\cite{Ball:2012cx}. While both the A14 and CUETP8M1 tunes derive from the Monash tune~\cite{Skands:2014pea}, they primarily differ in their multiple parton interaction (MPI)~\cite{PhysRevD.36.2019} settings. Specifically, the MPI \pt{} regularization parameter, \texttt{MultipartonInteractions:pT0Ref}, is set to 2.402 in CUETP8M1 and 2.09 in A14. Furthermore, the power law dependence of the MPI screening scale on the center-of-mass energy, \texttt{MultipartonInteractions:ecmPow}, differs between the two, with values of 0.252 for CUETP8M1 and 0.215 for A14. Additionally, the range parameter, indicating the color reconnection (CR) mechanism~\cite{Sjostrand:2004pf} probability, \texttt{ColourReconnection:range}, has the value of 1.80 in CUETP8M1 and 1.71 in A14. The phenomenological consequences of using these two tune configurations are confronted with charged-particle data in Figure~\ref{fig:FIG2} and subsequently compared for the event shape variables in Figure~~\ref{fig:FIG3}.

\herwig~7.2~\cite{Bellm:2015jjp} LO event generator was used to produce an additional set of simulated events. This MC generator implements a cluster hadronization scheme with parton shower (PS) ordered by emission angle and includes a model~\cite{Bahr:2008pv} to describe the underlying-event (UE) activity in a hard scattering process, and minimum-bias (MB) events. In addition, \herwigseventwo{} includes a simulation of MPI~\cite{Bahr:2008dy}, modeled by a combination of soft and hard interactions and by CR~\cite{Gieseke:2012ft}. The tune SoftTune~\cite{Gieseke:2016fpz}, based on the MMHT2014 LO PDF set~\cite{Harland-Lang:2014zoa}, is used during the event generation. This configuration, tuned to describe MB data, uses a value of 3.502 for the MPI \pt{} regularization parameter, \texttt{MPIHandler:pTmin0}, and the CR reconnection probability,  \texttt{ColourReconnector:ReconnectionProbability}, is set to 0.5.

Event simulations were also carried out using the recently released \epos~4.0 framework~\cite{Werner:2023zvo, Werner:2023fne} based on the parton-based Gribov Regge theory~\cite{Drescher:2000ha} using the default tune provided by the authors. In the Gribov-Regge theory of multiple scattering, each individual scattering event, termed a Pomeron, initiates a parton ladder. This ladder comprises a hard perturbative QCD scattering process, accompanied by both initial-state and final-state emissions of partons. Primary interactions in \eposfour{} are modeled using $S$-matrix, integrating advanced perturbative QCD and saturation effects. The multiple scattering approach in \eposfour{} significantly differs from the conventional MPI approach used in \pythiaeightthree{} or \herwigseventwo, featuring multiple cut Pomerons with soft partons on the external legs.

Figure~\ref{fig:FIG2_subfig1} illustrates the performance of these MC models in reproducing the charged-particle multiplicity distribution observed in 13 TeV $pp$ collisions. \pythiaeightthree{} with the A14 tuning, referred to as \pythiaeightthree{} (A14), describes the data reasonably well in the region $\Nch < 30$, but predicts too many events in the mid-$\Nch$ region. \pythiaeightthree{} with the CUETP8M1 tuning, denoted as \pythiaeightthree{} (CUETP8M1), describes the data well at low multiplicities and slightly overestimates the multiplicity in the mid-$\Nch$ range. \herwigseventwo{} (SoftTune) describes the data well at low and middle multiplicities, however slightly underestimates the number of high-multiplicity events compared to data. \eposfour{} generally describes the data well, however tends to strongly overestimate the number of charged particles in the region $\Nch > 100$. In terms of the mean number of primary charged particles, $\langle \Nch \rangle$, \pythiaeightthree{} (CUETP8M1), having $\langle \Nch \rangle = 14.16$, is the closest to the value of  $\langle \Nch \rangle = 13.88$ found in ATLAS data. Figure~\ref{fig:FIG2_subfig2} shows the multiplicity of charged particles as a function of pseudorapidity. While both \pythiaeightthree{} tunes and \herwigseventwo{} describe the ATLAS data reasonably well across the entire $\eta$ range, with a roughly constant mean particle density, \eposfour{} predicts a slightly larger multiplicity at larger $\etamod$ values. The charged-particle transverse momentum distribution, shown in Figure~\ref{fig:FIG2_subfig3}, is well described by both \pythiaeightthree{} tunes and \eposfour{}, while \herwigseventwo{} presents an underestimation in the high-$p_{T}$ region. Figure~\ref{fig:FIG2_subfig4} shows the mean transverse momentum versus the charged-particle multiplicity, with $\ptmean$ rising with $\Nch$ from 0.8 to 1.2 GeV. Both \pythiaeightthree{} tunes predict a steeper rise of $\ptmean$ with $\Nch$ than the data, a similar feature observed as well for \herwigseventwo{} prediction. \eposfour{} describes the region with $\Nch < 60$ quite well, however predicts a lower $\ptmean$ in the high-$\Nch$ region.

\section{Event shapes predictions by different MC generators}
\begin{figure*}[ht]
\centering
  \subfigure[]{
\includegraphics[height=0.22\textwidth]{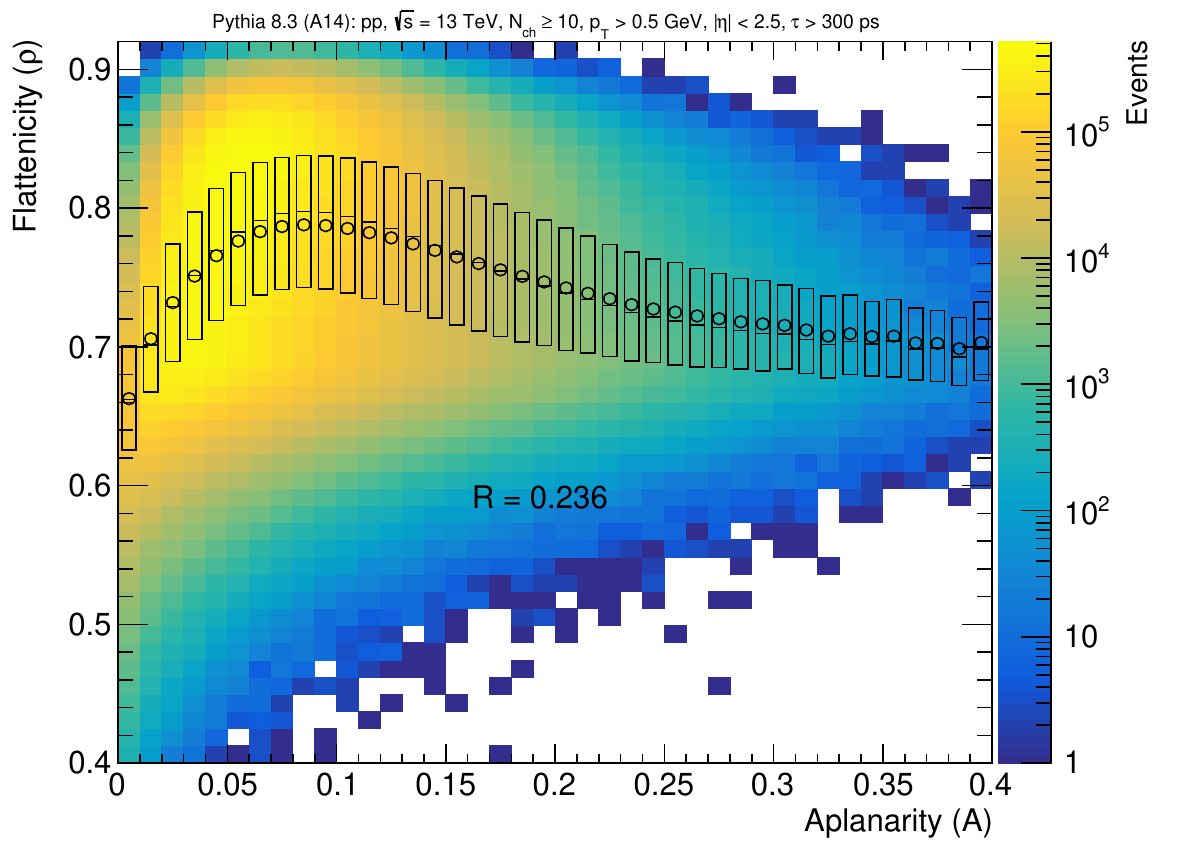}
  \label{fig:FIG4_subfig1}}
  \subfigure[]{
\includegraphics[height=0.22\textwidth]{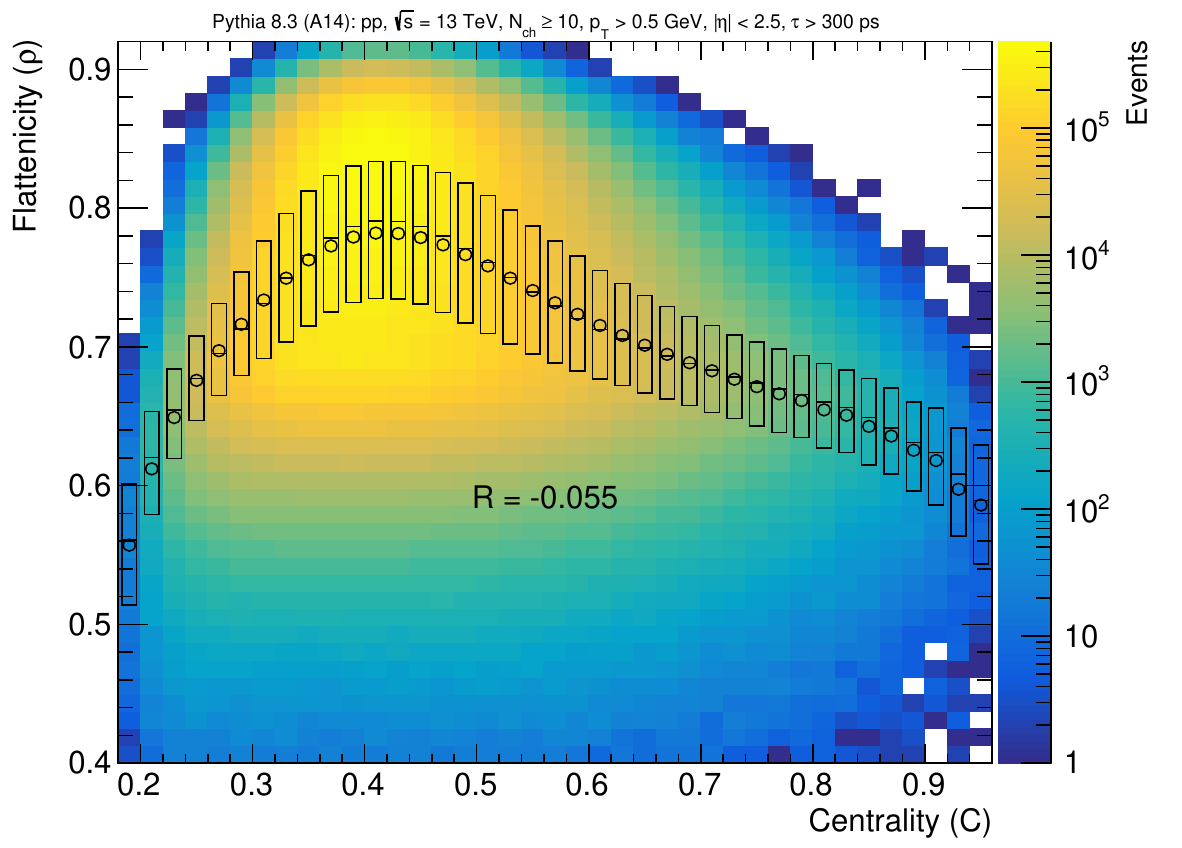}
  \label{fig:FIG4_subfig2}}
  \subfigure[]{
\includegraphics[height=0.22\textwidth]{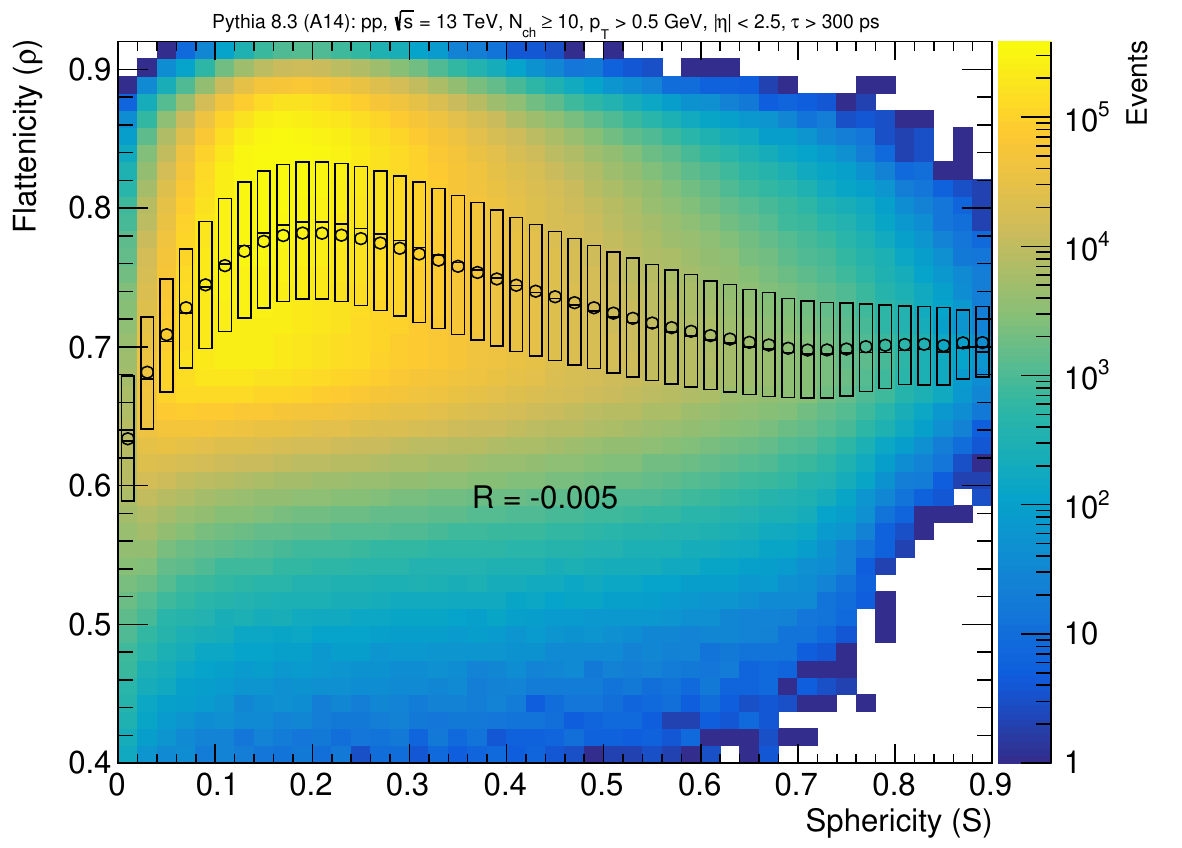}
  \label{fig:FIG4_subfig3}}
  \subfigure[]{
\includegraphics[height=0.22\textwidth]{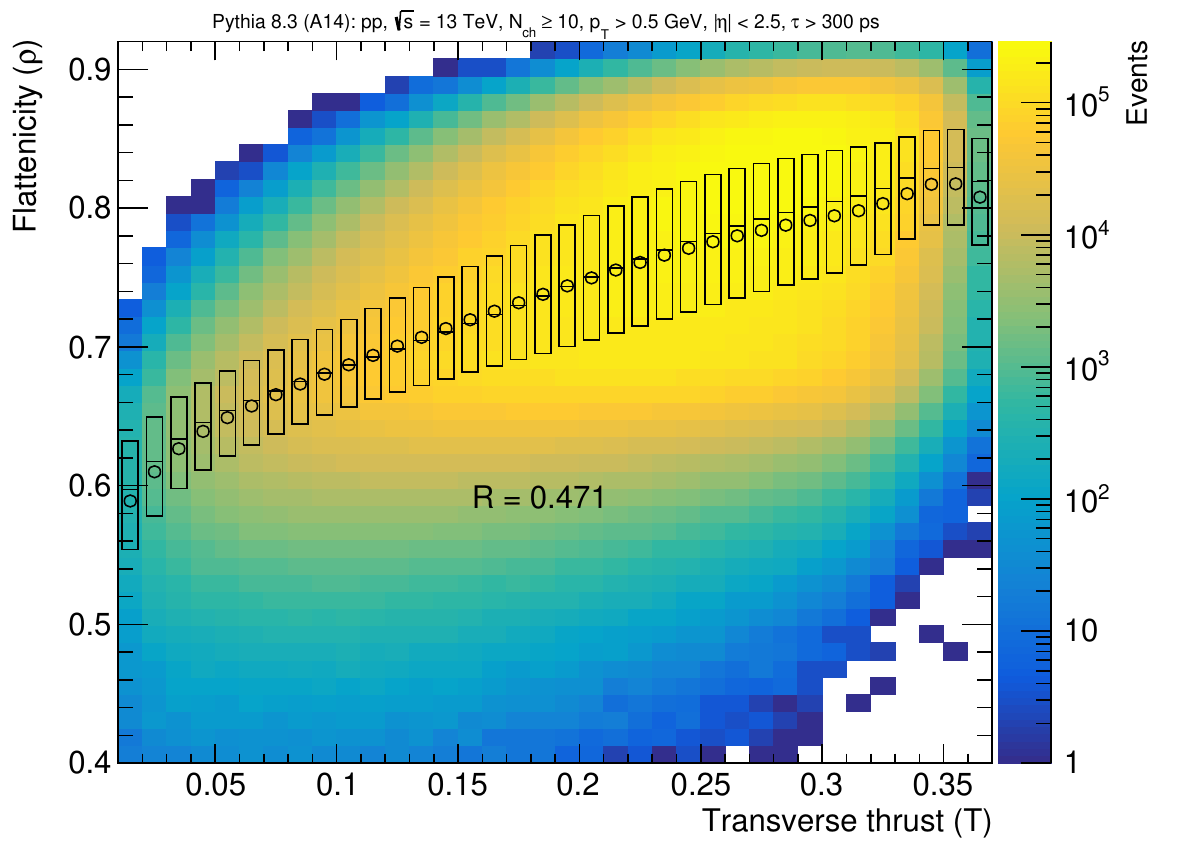}
  \label{fig:FIG4_subfig4}}
  \subfigure[]{
\includegraphics[height=0.22\textwidth]{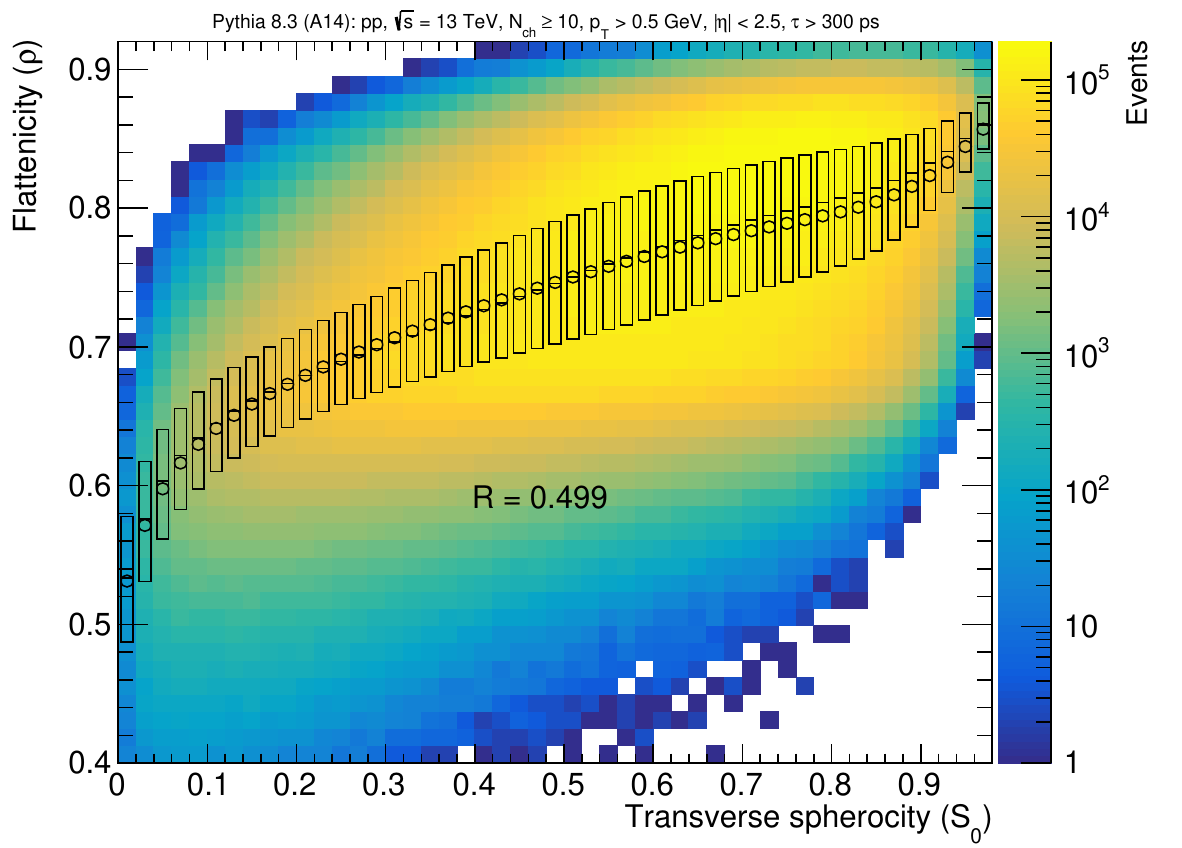}
  \label{fig:FIG4_subfig5}}
  \subfigure[]{
\includegraphics[height=0.22\textwidth]{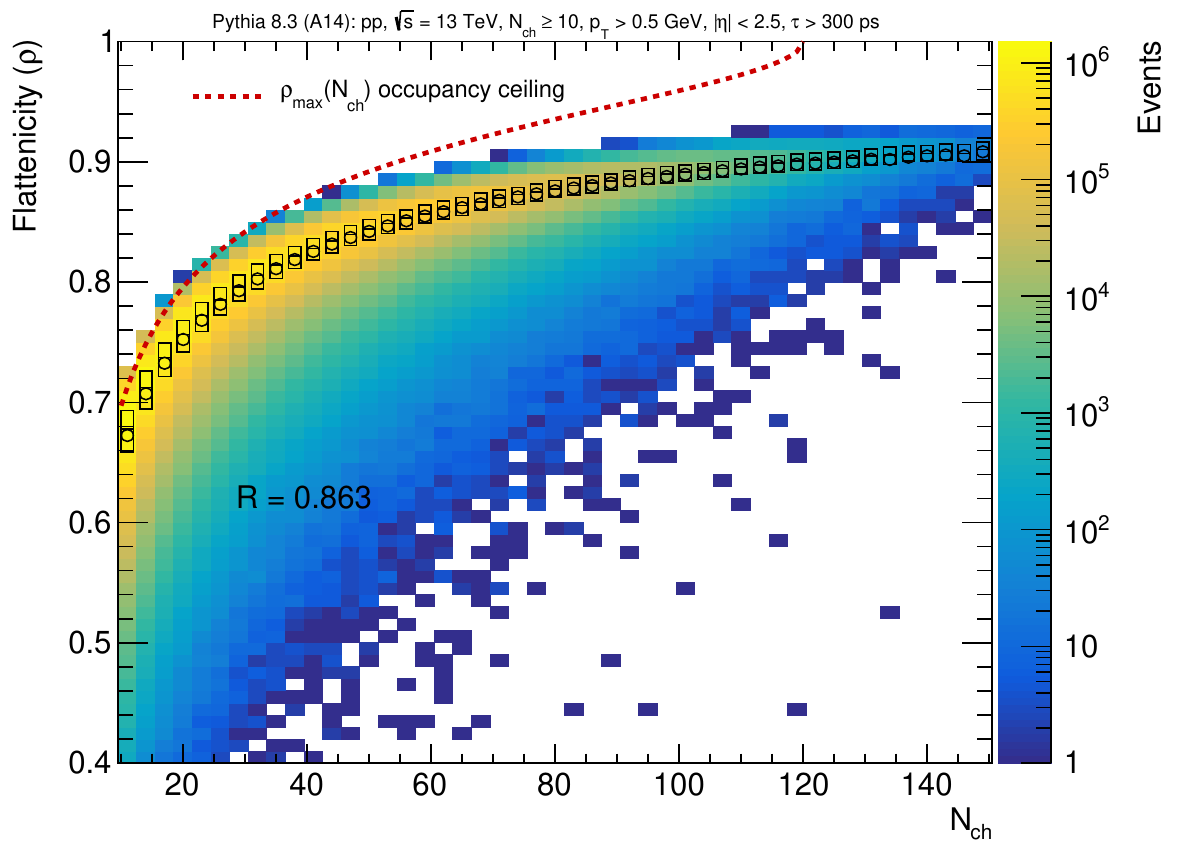}
  \label{fig:FIG4_subfig6}}
\caption{
Flattenicity as a function of 
(a) aplanarity,
(b) centrality,
(c) sphericity,
(d) transverse thrust, and 
(e) transverse spherocity, and
(f) charged-particle multiplicity, in $pp$ collisions at $\sqrt{s}=13$~TeV simulated with \pythiaeightthree{} with the A14 tune. The colored region represents the distribution of events whereas the box plot displays the spread of the data set. The box is drawn from the first to the third quartile of the distribution. The horizontal line in the middle of the box denotes the median value of flattenicity in each bin, while the mean value is shown as a circle. The Pearson correlation coefficient is shown in each plot. The red dotted line in panel~(f) indicates the maximum accessible flattenicity imposed by the finite cell occupancy.}
\label{fig:FIG4} 
\end{figure*}

Given that these four different MC models are able to reproduce the 13 TeV $pp$ collision data reasonably well, the normalized distributions of aplanarity, centrality, sphericity, transverse thrust, transverse spherocity and flattenicity as simulated by these generators are shown in Figure~\ref{fig:FIG3}. All the event shapes are constructed requiring at least ten primary charged particles with $p_{T} > 0.5$~GeV and within the pseudorapidity range of $\etamod < 2.5$. Given this range, for the calculation of the flattenicity variable the $\eta-\phi$ phase space is segmented into 10 bins along the $\eta$ axis, each with a width of 0.5, and 12 bins along the $\phi$ axis, each with a width of approximately $2\pi/12 \approx 0.52$ radians. One must notice that, as shown in~\cite{Ortiz:2022mfv}, flattenicity exhibits robustness against variations in cell size. In order to provide a comprehensive analysis of these distributions, we employ both the detailed shape descriptions and summary statistics. Our analysis focuses on four key statistical moments: the mean of the distribution (first moment); the variance (Var) which quantifies the dispersion of data points (second moment); the third moment which is the skewness of the distribution; and the kurtosis, the fourth moment that evaluates the tails of the distribution.

As observed from Figure~\ref{fig:FIG3_subfig1}, both \pythiaeightthree{} tunes and \eposfour{} show similar trends in the aplanarity ($A$) distribution, while \herwigseventwo{} shows a slightly higher yield at large aplanarity values. Figure~\ref{fig:FIG3_subfig2} shows the centrality ($C$) distribution for each of the four MC generators. \herwigseventwo{} and \pythiaeightthree{} predictions exhibit similar trends, with minor deviations emerging at low and high centrality values. In contrast, \eposfour{} presents a distinct distribution characterized by lower values in the mid to high centrality region. The sphericity ($S$) distributions are compared in Figure~\ref{fig:FIG3_subfig3}. Both \pythiaeightthree{} tunes present similar predictions, however \herwigseventwo{} produces more spherical events relative to the other MC event generators, with the highest mean sphericity value (0.210). The \eposfour{} model exhibits the highest skewness and kurtosis, resulting in a more asymmetric and heavier-tailed distribution. The distribution of transverse thrust ($T$), shown in Figure~\ref{fig:FIG3_subfig4}, presents similar trends across the MC predictions. \pythiaeightthree{} (A14) and \herwigseventwo{} predict notably similar topologies, with comparable values for each of the four statistical moments. The other two MC predictions do not show significant shape differences, differing only at low values of $T$, corresponding to pencil-like topology events. The bulk transverse spherocity ($S_0$) distribution, illustrated in Figure~\ref{fig:FIG3_subfig5}, displays broadly similar patterns across the MC predictions. The mean values range from 0.60 to 0.63, with \eposfour{} showing the highest value. Deviations are mainly observed at low and high $S_0$, corresponding to pencil-like and isotropic topologies, respectively. Finally, the comparison of the flattenicity distributions is shown in Figure~\ref{fig:FIG3_subfig6}. While similar trends can be seen between the two \pythiaeightthree{} tunes and \eposfour{}, the latter one largely deviates at high-$\rho$ values. This effect is correlated with \eposfour{} tendency to generate more low-$p_{T}$ particles, as can be seen in Figure~\ref{fig:FIG2_subfig1} and Figure~\ref{fig:FIG2_subfig4}. \herwigseventwo{} shows deviations at both low and high values of $\rho$ from the rest of the MC predictions. The four MC generators predict similar mean flattenicity values, ranging from 0.754 for \herwigseventwo{} to 0.765 for \pythiaeightthree{} (A14). These small differences may partly reflect variations in charged-particle multiplicity among the models. Differences in skewness and kurtosis values highlight the subtle variations in the event flattenicity predictions among the MC generators. While Table~\ref{tab:TABLE1} summarizes the event-shape distributions across MC generators, Figure~\ref{fig:FIG4} examines the event-by-event correlations between flattenicity and the other observables.

\section{Correlations between event shape variables}

\begin{figure*}[ht]
\centering
  \subfigure[]{
\includegraphics[height=0.225\textwidth]{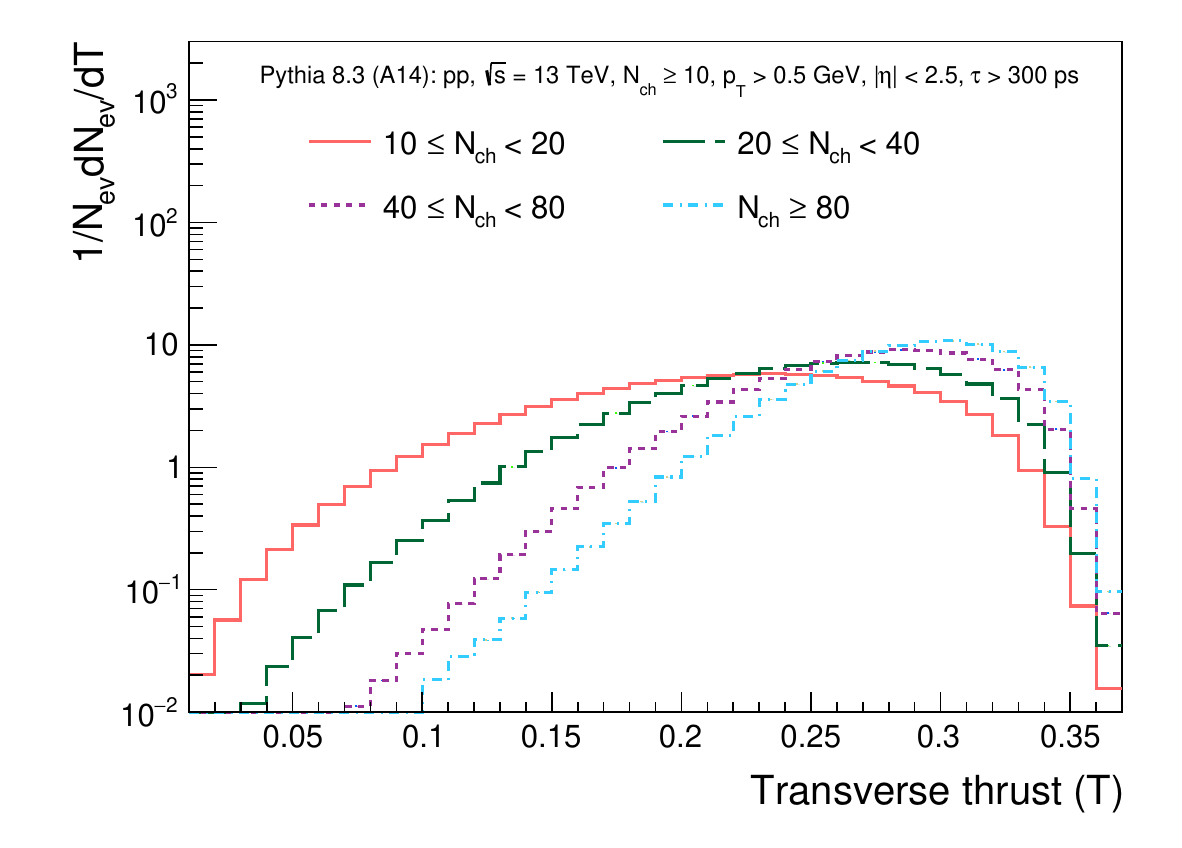}
  \label{fig:FIG5_subfig1}}
  \subfigure[]{
\includegraphics[height=0.225\textwidth]{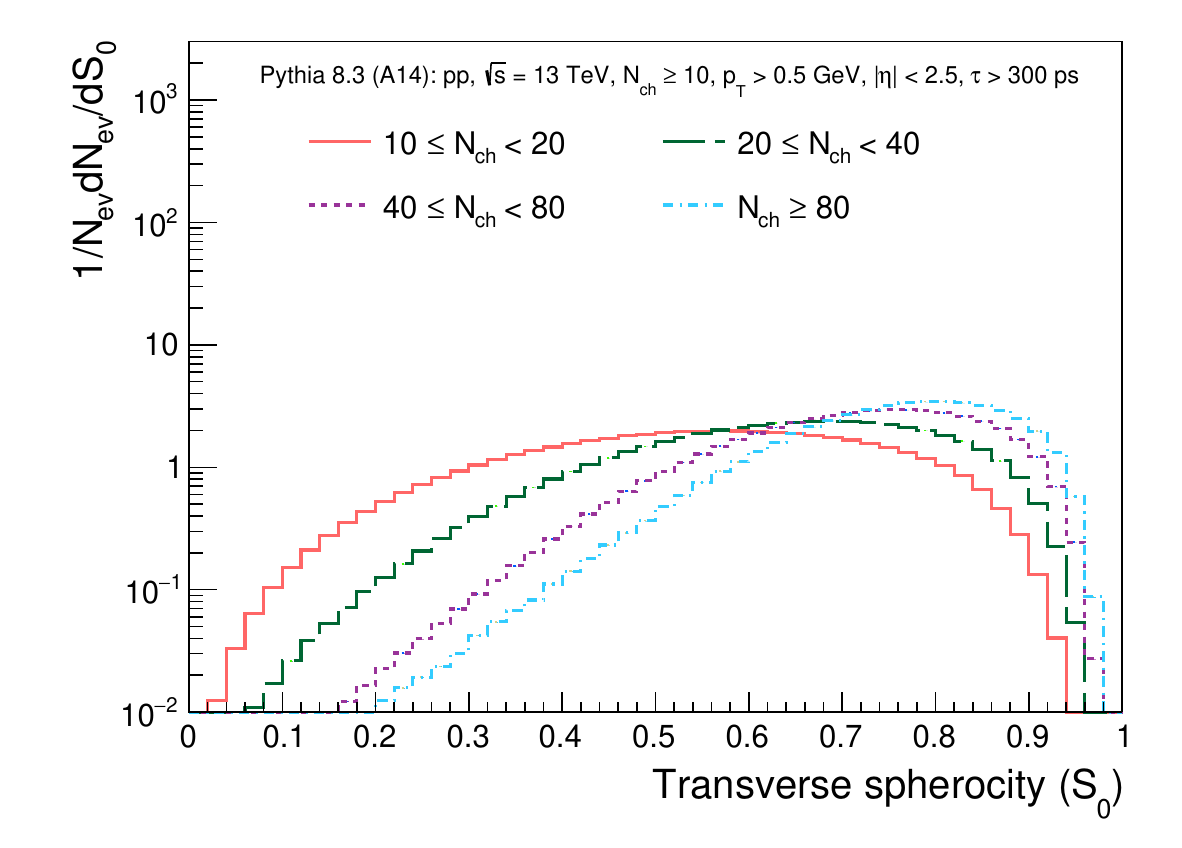}
  \label{fig:FIG5_subfig2}}
  \subfigure[]{
\includegraphics[height=0.225\textwidth]{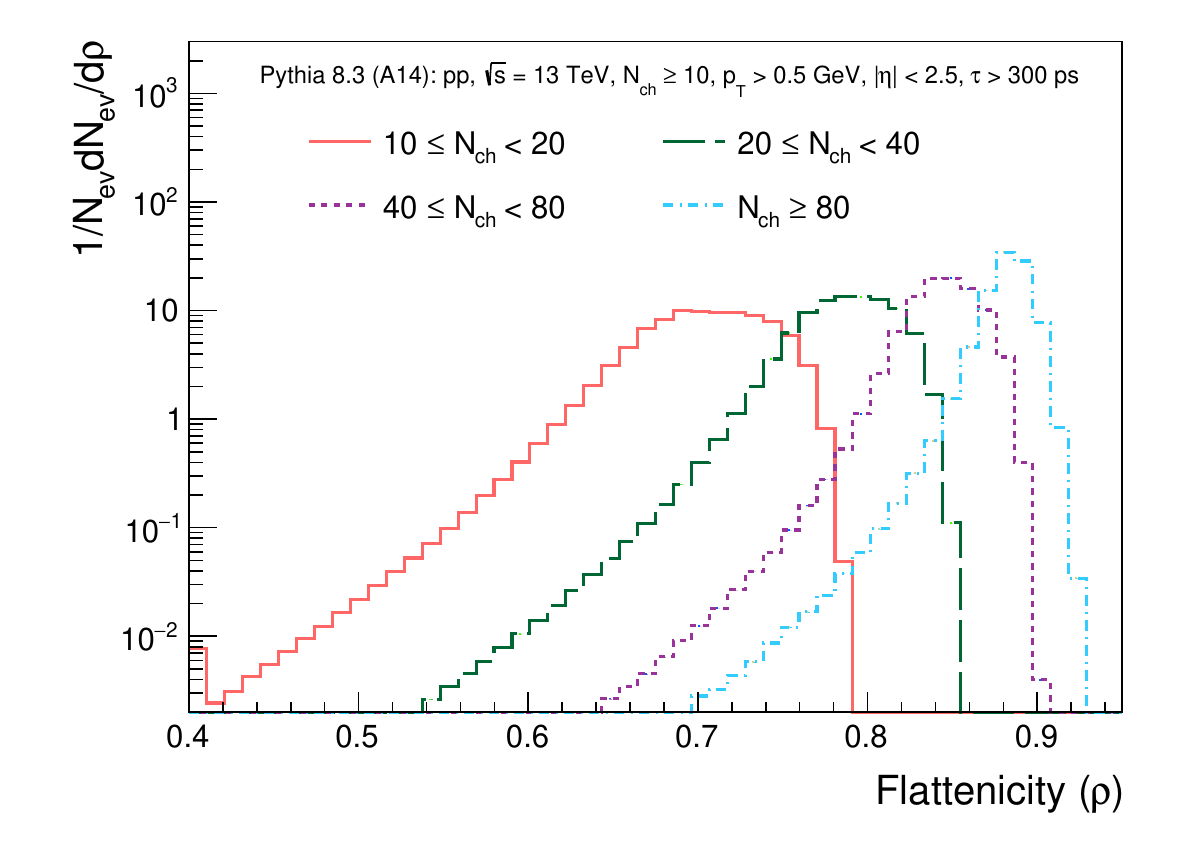}
  \label{fig:FIG5_subfig3}}
\caption{Normalized distributions of (a) transverse thrust, (b) transverse spherocity and (c) flattenicity for different charged-particle multiplicities as predicted by \pythiaeightthree{} with the A14 tune in $pp$ collisions at $\sqrt{s}=13$~TeV. Four different multiplicity classes are shown: $10 \leq \Nch < 20$ with a red solid line, $20 \leq \Nch < 40$ with a green dashed line, $40 \leq \Nch < 80$ with a purple dotted line and $\Nch \geq 80$ with a blue dash-dotted line.
}
\label{fig:FIG5} 
\end{figure*}

To demonstrate flattenicity's value in identifying isotropic events and the information it provides about the global shape of an event, we study its correlation with other event shape variables. Figure~\ref{fig:FIG4} shows the correlation between flattenicity and aplanarity, centrality, sphericity, transverse thrust and transverse spherocity, as simulated with \pythiaeightthree{} (A14). The analysis of the Pearson correlation coefficients, $R$, which quantify the linear component of these relations, reveals several important insights. First of all, we observe a very weak linear correlation of flattenicity with centrality ($R = -0.055$) and an almost negligible linear correlation with sphericity ($R = -0.005$). However, the corresponding two-dimensional distributions show a clear non-linear and non-monotonic dependence, indicating that the small Pearson coefficients do not imply the absence of a correlation between these observables. Secondly, flattenicity shows a moderate positive linear correlation with aplanarity ($R=0.236$), transverse thrust ($R=0.471$), and transverse spherocity ($R=0.499$). These correlations indicate a relation between the observables, but must be interpreted in light of the strong multiplicity dependence of $\rho$ discussed below.

In particular, the relationship between $\rho$ and $S_0$ presented in Figure~\ref{fig:FIG4_subfig5} shows a clear positive linear correlation and the means and medians are closely aligned, suggesting that the distributions of flattenicity within each bin are relatively symmetric. A similar conclusion can be drawn while examining $\rho$ as a function of $T$. These results highlight the relation between flattenicity and the transverse event-shape variables, which is further investigated by accounting for their common multiplicity dependence below.

Finally, Figure~\ref{fig:FIG4_subfig6} shows flattenicity as a function
of charged-particle multiplicity. A strong positive linear correlation
is observed, with $R=0.863$, confirming the strong multiplicity
dependence of $\rho$. At fixed $N_{\rm ch}$, however, events populate
a range of flattenicity values, showing that $\rho$ is not uniquely
determined by the charged-particle multiplicity. The upper boundary of
the accessible $\rho$ range is constrained by the finite number of
occupied cells. For $N_{\rm ch}\leq N_{\rm cell}$, the maximum
accessible value is given by:
\begin{equation}
\label{eq:rho_max}
\rho_{\rm max}(N_{\rm ch}) =
1-\sqrt{\frac{N_{\rm cell}-N_{\rm ch}}
{N_{\rm cell}N_{\rm ch}}}.
\end{equation}
In the present work, the $\eta-\phi$ phase space is divided into 120 cells, and the resulting occupancy ceiling is shown by the red dotted line in Figure~\ref{fig:FIG4_subfig6}. The finite spread of $\rho$ below this limit at a fixed $N_{\rm ch}$ reflects differences in the distribution of $p_{T}$ activity among the cells.

To further quantify the relation between $\rho$ and the transverse event-shape variables after accounting for $N_{\rm ch}$, we calculate the partial Pearson correlation coefficient:

\begin{equation}
\label{eq:partial_corr}
R(\rho,X|N_{\rm ch}) =
\frac{R(\rho,X)-R(\rho,N_{\rm ch})R(X,N_{\rm ch})}
{\sqrt{[1-R^2(\rho,N_{\rm ch})][1-R^2(X,N_{\rm ch})]}},
\end{equation}
where $X$ represents either $S_0$ or $T$. Using the correlation coefficients obtained
with \pythiaeightthree{} (A14), we find $R(\rho,S_0|N_{\rm ch})=0.38$ and
$R(\rho,T|N_{\rm ch})=0.33$. These results indicate that moderate linear correlations remain after accounting for the common linear dependence on $N_{\rm ch}$. Given the non-linear dependence of $\rho$ on $N_{\rm ch}$ near the occupancy ceiling, these partial correlation coefficients should be regarded as indicative.

We also studied the correlation between $\rho$ and $S_0$ in three narrow multiplicity intervals:
$20 \leq N_{\rm ch}<30$, $40 \leq N_{\rm ch}<50$, and
$60 \leq N_{\rm ch}<70$. The corresponding Pearson coefficients
are $R=0.380$, $0.333$, and $0.316$, respectively.
The persistent positive correlations indicate that flattenicity
retains sensitivity to event shape beyond its dependence on multiplicity.

\section{Isotropic events in four multiplicity classes}

\begin{table*}[ht]
\begin{ruledtabular}
\centering
\caption{Charged-particle multiplicity classes ($\Nch$) and their corresponding range of $S_0$, $T$ and $\rho$ for the top 10\% of events in each multiplicity class considered as isotropic. Among the events selected within the defined flattenicity range, the last three columns show the fractions that also satisfy the $S_0$ criterion ($\rho \land S_0$), the $T$ criterion ($\rho \land T$), and both the $S_0$ and $T$ criteria simultaneously ($\rho \land S_0 \land T$), respectively. Values are taken for $pp$ collisions at $\sqrt{s}=13$~TeV simulated with \pythiaeightthree{} (A14). For the $\rho$ thresholds shown, Eq.~\ref{eq:rho_max} gives minimum accessible $N_{\rm ch}$ values of 15, 25, 40, and 55, respectively. Thus, events with $N_{\rm ch}=10$--14 and 20--24 cannot satisfy the top-10\% $\rho$ selection in the first two multiplicity classes.}
\small
\begin{tabular}{ c | c  c  c  | c c c}
\textbf{Multiplicity class ($\Nch$)}
& \multicolumn{3}{c}{\textbf{Isotropic events (highest 10\%)}}
& \multicolumn{3}{c}{\textbf{Fractions of $\rho$-selected events (\%)}} \\
& $S_{0}$ range & $T$ range & $\rho$ range
& $\rho \land S_{0}$ & $\rho \land T$ & $\rho \land S_{0} \land T$ \\
$10 - 20$ & $0.77 - 1.00$ & $0.30 - 0.36$ & $0.75 - 1.00$ & 18.0 & 19.6 & 13.4 \\
$20 - 40$ & $0.83 - 1.00$ & $0.31 - 0.36$ & $0.82 - 1.00$ & 17.4 & 18.3 & 12.7 \\ 
$40 - 80$ & $0.87 - 1.00$ & $0.32 - 0.36$ & $0.87 - 1.00$ & 16.7 & 17.1 & 12.0 \\
$\geq 80$ & $0.89 - 1.00$ & $0.33 - 0.36$ & $0.90 - 1.00$ & 16.0 & 15.6 & 11.2 \\ 
\end{tabular}
\label{tab:TABLE3}
\end{ruledtabular}
\end{table*}

\begin{table*}[ht]
\begin{ruledtabular}
\centering
\caption{Mean values of $\Nch$, $p_{T}$, $\mathrm{Var}(p_T)$, and $\mathrm{Var}(\eta)$, for events in the highest multiplicity class ($\Nch \geq 80$) for the top 10\% most isotropic events based on $S_0$, $T$ and $\rho$ ranges. Results are shown for \pythiaeightthree{} with the A14 tune, \pythiaeightthree{} with the CUETP8M1 tune, \herwigseventwo{} with the SoftTune and \eposfour{} with the author tune in $pp$ collisions at $\sqrt{s}=13$~TeV. The statistical uncertainties on the values are found to be negligible.}
\small
\begin{tabular}{ c | c  c  c | c  c  c | c  c  c  | c  c  c }

\textbf{MC Generator}
& \multicolumn{3}{c}{\textbf{$\bm{\langle}\text{\bfseries N}_{\text{\bfseries ch}}\bm{\rangle}$}}
& \multicolumn{3}{c}{\textbf{$\bm{\langle p_T \rangle\,[\mathrm{GeV}]}$}}
& \multicolumn{3}{c}{\textbf{$\bm{\langle \mathrm{Var}(p_T) \rangle\,[\mathrm{GeV}^2]}$}}
& \multicolumn{3}{c}{\textbf{$\bm{\langle \mathrm{Var}(\eta) \rangle}$}} \\

& {$S_0$} & {$T$} & {$\rho$}
& {$S_0$} & {$T$} & {$\rho$}
& {$S_0$} & {$T$} & {$\rho$}
& {$S_0$} & {$T$} & {$\rho$} \\

\scshape{Pythia} 8.3 (A14)
& 90.2 & 90.2 & 102.8
& 1.14 & 1.15 & 1.13
& 0.51 & 0.52 & 0.45
& 1.98 & 1.98 & 1.99 \\

\scshape{Pythia} 8.3 (CUETP8M1)
& 90.5 & 90.4 & 104.1
& 1.17 & 1.17 & 1.15
& 0.54 & 0.56 & 0.48
& 1.96 & 1.96 & 1.97 \\

\scshape{Herwig} 7.2 (SoftTune)
& 90.9 & 90.6 & 103.4
& 1.18 & 1.19 & 1.17
& 0.61 & 0.63 & 0.52
& 1.92 & 1.91 & 1.92 \\

\scshape{Epos} 4 (Author tune)
& 94.8 & 94.6 & 113.6
& 1.12 & 1.12 & 1.11
& 0.44 & 0.46 & 0.40
& 1.96 & 1.96 & 1.94 \\

\end{tabular}
\label{tab:TABLE4}
\end{ruledtabular}
\end{table*}

The differential study of particle production as a function of both multiplicity and event shape is crucial for understanding not only the transition from jetty to isotropic events, but also the underlying dynamics of particle production and the contributions of hard and soft processes. In the following, we consider the two observables with the highest correlation to flattenicity, i.e. transverse thrust and transverse spherocity, and study those distributions in bins of primary-charged-particle multiplicities. 

Figure~\ref{fig:FIG5} presents the transverse thrust, transverse spherocity and flattenicity distributions for $pp$ collisions at $\sqrt{s}=13$~TeV simulated with \pythiaeightthree{} (A14), categorized into four different charged-particle multiplicity classes. It should be noted that, for a fixed $\Nch$, the maximum accessible value of $\rho$ is constrained by the finite number of occupied cells, as quantified by Eq.~\ref{eq:rho_max}. Thus, the migration of the flattenicity distribution toward larger values with increasing multiplicity is partly driven by this occupancy constraint. Both the transverse thrust and spherocity distributions show a peak, with the location of the peak shifting towards higher $S_0$ or $T$ values as $\Nch$ increases, suggesting an increase in isotropic events. As one observes, in each of the four different $\Nch$ classes, both $S_0$ and $T$ are distributed across the entire range of the event shape. Hence, events with $ 20 \leq \Nch < 40 $ can produce extreme values of $S_0$ or $T$, however such values may also be produced by events with other charged-particle multiplicities. Flattenicity has clearly distinct endpoints for each exclusive $\Nch$ class, and the event-shape distribution is increasingly dominated by events with larger $\Nch$ as $\rho$ increases. The transverse thrust and spherocity distributions show a consistent
evolution toward more isotropic configurations as $\Nch$ increases, in
agreement with previous measurements in high-multiplicity $pp$
collisions~\cite{ATLAS:2012uka,CMS:2018svp,ALICE:2019dfi,ALICE:2023bga}.
The flattenicity distribution also shifts toward larger values of $\rho$
with increasing multiplicity, although this evolution should be interpreted
taking into account the occupancy constraint discussed above.

The information provided by flattenicity is further
explored through the analysis of the top 10\% most isotropic events selected separately with flattenicity, transverse spherocity, and transverse thrust in each multiplicity class, as summarized in Table~\ref{tab:TABLE3}. All percentages quoted below are conditional on the flattenicity selection. For the lowest $10 \leq \Nch < 20$ region studied, only 18\% of events in the highest 10\% flattenicity range also meet the highest 10\% $S_0$ criterion ($ \rho \land S_{0}$), however only 13.4\% of events meet both the $ S_0 $ and $T $ criteria ($ \rho \land S_0 \land T $) simultaneously. For the highest $ \Nch \geq 80$ charged-particle multiplicity class, only 15.6\% of events fall within the defined flattenicity range and further meet the $T$ criterion ($ \rho \land T $). The observed $\rho\land S_0$ fraction decreases from 18.0\% to 16.0\% with increasing multiplicity, but remains above the 10\% expectation for statistically independent top-10\% selections. However, only 11.2\% of events meet all three criteria, suggesting that flattenicity selects a partially distinct subset of isotropic events compared to $S_0$ and $T$, with the occupancy ceiling contributing to the observed differences.

In order to continue investigating the detailed properties of isotropic events selected via different event shape variables, Table~\ref{tab:TABLE4} presents the mean values of key observables for the top 10\% most isotropic events, ranked separately by $S_0$, $T$ and $\rho$, within the highest multiplicity class. A consistent pattern is observed across all generators: events selected via flattenicity exhibit significantly higher $\langle \text{N}_{\text{ch}} \rangle$ compared to those selected via $S_0$ or $T$. This is expected given the strong linear correlation between $\rho$ and $N_{\rm ch}$ ($R=0.86$). Values of $\ptmean$ show a modest but systematic decrease in $\rho$-selected events across all generators, however this is accompanied by a clear suppression of the transverse momentum variance, which is notably lowest for $\rho$ in all cases. This is particularly interesting because $\langle p_T\rangle$ generally increases with $N_{\rm ch}$, as shown in
Figure~\ref{fig:FIG2_subfig4}. The observed behavior is consistent with the $p_T$-weighted definition of flattenicity, which disfavors large cell-to-cell transverse-momentum fluctuations associated with hard particles. In contrast, the pseudorapidity variance, $\langle \mathrm{Var}(\eta) \rangle$, remains very similar among the three selections, with no systematic ordering across the MC models. Together, these trends demonstrate that flattenicity selects higher-multiplicity events with softer and narrower  $p_{T}$ distributions. This behavior, observed across all four MC generators, supports the complementary sensitivity of flattenicity to the transverse-momentum structure of isotropic events in $pp$ collisions.

\section{Conclusions}
In this paper, we have studied the recently introduced flattenicity event shape variable and constructed a series of benchmark hedgehog-like event configurations. We review the performance of several state-of-the-art MC event generators in reproducing the 13 TeV $pp$ collision data, and employ both detailed shape descriptions and summary statistics to analyze flattenicity alongside other common variables such as aplanarity, centrality, sphericity, transverse thrust, and transverse spherocity. This approach allowed us to capture essential aspects of these variables such as central tendencies and dispersion. Our results demonstrate that, despite its strong multiplicity dependence, flattenicity retains moderate residual correlations with transverse spherocity and thrust after accounting for
their common linear dependence on multiplicity. Furthermore, flattenicity selects events with softer and narrower transverse-momentum distributions, providing complementary information for characterizing isotropic events with hedgehog-like structures. We encourage experimental collaborations to undertake further measurements of flattenicity, as such data would offer deeper insights into the particular phase-space probed by this newly introduced variable.

\section*{Acknowledgment}
The authors acknowledge the technical support of Luciano Diaz and Eduardo Murrieta for the maintenance and operation of the computing farm at ICN-UNAM. Support for this work has been received from the Mexican Secretary of Science, Humanities, Technology and Innovation SECIHTI under Grant No. CBF-2025-I-173, and from DGAPA-UNAM under the Grant PAPIIT No. IA103626.

\section*{Data availability}
The data that support the findings of this article are not publicly available upon publication because it is not technically feasible and/or the cost of preparing, depositing, and hosting the data would be prohibitive within the terms
of this research project. The data are available from the authors upon reasonable request.


\appendix*
\section{Additional tables}

The mean value, variance, skewness and kurtosis of the six event shape
distributions as predicted by \pythiaeightthree{} with the A14 tune,
\pythiaeightthree{} with the CUETP8M1 tune,
\herwigseventwo{} and \eposfour{} in $pp$ collisions at $\sqrt{s}=13$~TeV are given in
Table~\ref{tab:TABLE1}.

The Pearson correlation coefficients between flattenicity and the other event-shape variables, as well as with charged-particle multiplicity and the number of multiple parton interactions, are presented in Table~\ref{tab:TABLE2}. The correlation with $N_{\rm MPI}$ is stronger for $N_{\rm ch}$ ($R=0.66$) than for $\rho$ ($R=0.56$). Using Eq.~\ref{eq:partial_corr}, we estimate $R(\rho,N_{\rm MPI}|N_{\rm ch})\approx -0.02$, indicating no appreciable additional linear correlation with $N_{\rm MPI}$ beyond multiplicity in the present kinematic acceptance. This differs from the configuration of Ref.~\cite{Ortiz:2022mfv}, where flattenicity and charged-particle multiplicity are measured in separate acceptances.

\onecolumngrid

\begin{table}[!htbp]
\begin{ruledtabular}
\centering
\caption{
Mean value, variance, skewness and kurtosis of aplanarity, centrality, sphericity, transverse thrust, transverse spherocity and flattenicity as predicted by \pythiaeightthree{} with the A14 tune, \pythiaeightthree{} with the CUETP8M1 tune, \herwigseventwo{} with the SoftTune and \eposfour{} with the author tune in $pp$ collisions at $\sqrt{s}=13$~TeV. The statistical uncertainties on the values are found to be negligible.
}
\small
\begin{tabular}{ c | c  c  c  c | c  c  c  c | c  c  c  c }

\textbf{MC Generator}
& \multicolumn{4}{ c }{\textbf{Aplanarity}}
& \multicolumn{4}{ c }{\textbf{Centrality}}
& \multicolumn{4}{ c }{\textbf{Sphericity}} \\

& {Mean} & {Var} & {Skewness} & {Kurtosis}
& {Mean} & {Var} & {Skewness} & {Kurtosis}
& {Mean} & {Var} & {Skewness} & {Kurtosis} \\

\scshape{Pythia} 8.3 (A14)
& 0.062 & 0.001 & 1.268 & 3.238
& 0.424 & 0.006 & 0.784 & 1.403
& 0.204 & 0.011 & 1.348 & 2.859 \\

\scshape{Pythia} 8.3 (CUETP8M1)
& 0.062 & 0.001 & 1.321 & 3.322
& 0.427 & 0.007 & 0.783 & 1.277
& 0.206 & 0.013 & 1.329 & 2.602 \\

\scshape{Herwig} 7.2 (SoftTune)
& 0.064 & 0.001 & 1.394 & 3.596
& 0.431 & 0.007 & 0.781 & 1.263
& 0.210 & 0.013 & 1.339 & 2.647 \\

\scshape{Epos} 4 (Author tune)
& 0.060 & 0.001 & 1.233 & 3.140
& 0.410 & 0.005 & 0.821 & 1.774
& 0.188 & 0.009 & 1.403 & 3.431 \\

& \multicolumn{4}{ c }{\textbf{Transverse thrust}}
& \multicolumn{4}{ c }{\textbf{Transverse spherocity}}
& \multicolumn{4}{ c }{\textbf{Flattenicity}} \\

& {Mean} & {Var} & {Skewness} & {Kurtosis}
& {Mean} & {Var} & {Skewness} & {Kurtosis}
& {Mean} & {Var} & {Skewness} & {Kurtosis} \\

\scshape{Pythia} 8.3 (A14)
& 0.241 & 0.004 & -0.590 & -0.055
& 0.612 & 0.031 & -0.475 & -0.329
& 0.765 & 0.004 & -0.287 & -0.478 \\

\scshape{Pythia} 8.3 (CUETP8M1)
& 0.237 & 0.004 & -0.548 & -0.157
& 0.598 & 0.032 & -0.427 & -0.419
& 0.757 & 0.004 & -0.214 & -0.437 \\

\scshape{Herwig} 7.2 (SoftTune)
& 0.239 & 0.004 & -0.555 & -0.121
& 0.605 & 0.030 & -0.434 & -0.380
& 0.754 & 0.004 & -0.108 & -0.582 \\

\scshape{Epos} 4 (Author tune)
& 0.247 & 0.003 & -0.653 & 0.133
& 0.628 & 0.028 & -0.538 & -0.187
& 0.757 & 0.004 & -0.299 & -0.177 \\

\end{tabular}
\label{tab:TABLE1}
\end{ruledtabular}
\end{table}

\begin{table}[!htbp]
\begin{ruledtabular}
\centering
\caption{Pearson correlation coefficients between flattenicity and other event-shape variables, as well as with charged-particle multiplicity ($N_{\rm ch}$) and number of multiple parton interactions ($N_{\rm MPI}$), in $pp$ collisions at $\sqrt{s}=13$~TeV. The central values represent the average correlation, and uncertainties reflect the standard deviation between the nominal \pythiaeightthree{} with the A14 tune simulation and the predictions with \pythiaeightthree{} with the CUETP8M1 tune, \herwigseventwo{} with the SoftTune and \eposfour{} with the author tune. For $N_{\rm MPI}$, the uncertainty reflects the difference between the nominal \pythiaeightthree{} A14 tune and the \pythiaeightthree{} CUETP8M1 tune.}
\small
\begin{tabular}{ l | c c c c c c c c }
\textbf{Variable}
& $\rho$ & $A$ & $C$ & $S$ & $S_0$ & $T$ & $N_{\rm ch}$ & $N_{\rm MPI}$ \\
\hline

Flattenicity ($\rho$)
& 1 & & & & & & & \\

Aplanarity ($A$)
& $0.24 \pm 0.02$ & 1 & & & & & & \\

Centrality ($C$)
& $-0.06 \pm 0.01$
& $0.68 \pm 0.02$
& 1 & & & & & \\

Sphericity ($S$)
& $-0.01 \pm 0.01$
& $0.77 \pm 0.02$
& $0.87 \pm 0.02$
& 1 & & & & \\

Transverse spherocity ($S_{0}$)
& $0.50 \pm 0.02$
& $0.42 \pm 0.02$
& $-0.10 \pm 0.01$
& $-0.04 \pm 0.02$
& 1 & & & \\

Transverse thrust ($T$)
& $0.47 \pm 0.02$
& $0.41 \pm 0.02$
& $0.09 \pm 0.01$
& $0.04 \pm 0.02$
& $0.93 \pm 0.01$
& 1 & & \\

 Multiplicity ($N_{\rm ch}$) 
& $0.86 \pm 0.01$
& $0.17 \pm 0.02$
& $-0.02 \pm 0.02$
& $0.01 \pm 0.02$
& $0.37 \pm 0.01$
& $0.36 \pm 0.01$
& 1 & \\

Number of MPI ($N_{\rm MPI})$
& $0.56 \pm 0.01$
& $0.10 \pm 0.02$
& $0.00 \pm 0.02$
& $0.01 \pm 0.02$
& $0.21 \pm 0.01$
& $0.20 \pm 0.01$
& $0.66 \pm 0.01$
& 1 \\

\end{tabular}
\label{tab:TABLE2}
\end{ruledtabular}
\end{table}

\FloatBarrier

\providecommand{\noopsort}[1]{}\providecommand{\singleletter}[1]{#1}%
%

\end{document}